\documentclass[preprint,12pt]{elsarticle}
\usepackage{adjustbox}
\usepackage{array}
\usepackage{placeins}
\graphicspath{ {./figures/} }
\usepackage{hyperref}
\hypersetup{hidelinks,pdftitle={Who idles at the charger? Concentration of idle time, transitions into idling and what transfers across electric vehicle charging settings},pdfauthor={Zahra Nazari, Mir Sayed Shah Danish}}
\usepackage{float}
\usepackage{verbatim} %
\usepackage{xcolor}
\newcommand{\rev}[1]{#1}
\newcommand{\revf}[1]{#1} %
\restylefloat{figure}
\floatstyle{plaintop} %
\restylefloat{table}

\makeatletter
\def\ps@pprintTitle{\let\@oddhead\@empty\let\@evenhead\@empty\def\@oddfoot{\hfill\thepage\hfill}\let\@evenfoot\@oddfoot}
\makeatother

\biboptions{authoryear}

\makeatletter\let\RevOrigFloatcPlain\floatc@plain\renewcommand\floatc@plain[2]{\pdfcolorstack\@pdfcolorstack push{\current@color}\RevOrigFloatcPlain{#1}{#2}\pdfcolorstack\@pdfcolorstack pop}\makeatother %
\begin{document}
\begin{frontmatter}

\title{Who idles at the charger? Concentration of idle time, transitions into idling and what transfers across electric vehicle charging settings}

\author[label1]{Zahra Nazari\corref{cor1}}
\ead{zahranazari@cunet.carleton.ca}

\author[label2]{Mir Sayed Shah Danish}
\ead{danish@repaus.org}

\cortext[cor1]{Corresponding author.}
\address[label1]{Department of Electronics, Carleton University, Ottawa, ON, Canada}
\address[label2]{Department of Corporate Strategy and Governance, Research and Education Promotion Association (REPA) LLC, Sacramento, CA, USA}

\begin{abstract}
At workplace charging sites, vehicles often stay connected long after charging stops, occupying ports that other drivers need. We ask who idles, how drivers move into idling, and which findings carry over to other settings. From 60,965 public Adaptive Charging Network sessions, we built 656 profiles of identifiable, regular users and analyzed them with Mapper, a topological method that represents behavior as a graph of overlapping local clusters, testing every quantitative claim against a simpler control. Idle time accounted for 44.8\% of connected port-hours and was concentrated among few users (Gini coefficient 0.69). Selected from data before July 2019, a long-dwell archetype captured 62\% of the potential busy-time relief of a universal idle limit over the next eight months, matching a ranking by past idle time (63\%) and more than twice a random group (27\%). Short stays that began earlier in the day, rather than afternoon top-ups, were the most common origin of moves into long-dwell idling, also on a graph built from earlier data, after matching transitions on distance from long-dwell behavior, and without clustering. Simpler tools matched Mapper for prediction, early warning, targeting and ranking users between groups. In public charging in Palo Alto (2,921 profiles) and at a South Korean operator (956 profiles), the workplace archetypes did not transfer, whereas idle concentration and the targeting gain replicated where idle time is recorded. The claim-audit protocol and code are reusable for other repeated-event behavioral data.
\end{abstract}


\end{frontmatter}

\section{Introduction}
\label{M-sec:introduction}

Workplace charging is becoming a central part of electric vehicle (EV) infrastructure because vehicles typically remain parked for most of the working day \citep{lee2019acndata,andrenacci2025workplace}. Yet how much demand a site can serve depends less on the number of ports than on how drivers use them. Some drivers plug in, charge, and depart; others finish charging quickly but keep the port occupied for the rest of the day. In the data studied here, 44.8\% of all connected port-hours were idle, with the vehicle still plugged in after it had stopped drawing power. Operators considering idle fees, move-your-vehicle notifications, or capacity planning therefore need to know who idles, how drivers enter idling, and whether these patterns generalize beyond a single site.

This paper addresses these three questions for workplace charging and evaluates which results carry over to other settings. We find, first, that idle time is highly concentrated: the third of users with the most idle time held 85\% of it (Gini coefficient 0.69), and users selected from earlier data, either as a long-dwell archetype or by ranking their past idle time, captured about three-fifths of the potential busy-time relief of a universal idle limit in later months, against about a quarter for random users. Second, short stays are behaviorally heterogeneous: short stays that begin earlier in the day, unlike afternoon top-ups, are the most frequent source of observed transitions into long-dwell idling, and this pattern persists when groups are defined using earlier data only, when transitions are matched on their distance from long-dwell behavior, and when short stays are split by arrival time without clustering. Third, in public charging data from Palo Alto and from a commercial operator in South Korea, the specific workplace archetypes do not transfer. Even so, the concentration of idle time and the value of targeting replicate in Palo Alto (where idle time is recorded).

To obtain these findings, we use Mapper, a topological data analysis method that represents a dataset as a graph of overlapping local clusters \citep{singh2007mapper,carlsson2009topology}. Mapper is well suited to charging behavior, which varies continuously and tends to form only weakly separated groups. Because it imposes no parametric shape on clusters, it can accommodate skewed or branching regions common in durations and times of day rather than forcing them into convex or Gaussian forms; because overlap is explicit, users near group boundaries are identified from local structure instead of a fitted probability model  (although Section~\ref{M-sec:robust_results} shows that a nearest-neighbor computation without the graph reproduces this ranking); and because the output is a graph, it directly encodes which behaviors border one another. Mapper has uncovered structure missed by conventional clustering in cancer genomics and brain imaging \citep{nicolau2011breast,saggar2018brain}, but to our knowledge it has not been applied to EV charging. Existing EV segmentations assign each user to one group or give session-level membership probabilities under a parametric model; none follows the same users on a fixed map over time, and few test their groups on a second dataset or against a simpler control (Table~\ref{M-tab:prior}). This study addresses these gaps. Since claims of added value are easy to assert and difficult to verify, we evaluate each purported benefit against simpler controls—including K-means and a Gaussian mixture—using later data and two additional datasets.

The main contributions are as follows:
\begin{enumerate}
\item Empirical findings on who idles at workplace chargers and how drivers move into idling for identifiable, regular users: a strong concentration of idle time, which a direct ranking of past idle time captures as well as any segmentation; an association between earlier arrival among short stays and later transitions into long-dwell idling, which replicates on later data, together with an early-warning signal for these transitions; and five interpretable archetypes nested within three statistically preferred groups. Replications on 2,921 public charging profiles from Palo Alto and 956 profiles from a commercial operator in South Korea distinguish findings that transfer from those specific to workplaces.

\item A reproducible, baseline-controlled framework for evaluating topology-based behavioral segmentation, organized as a claim-audit protocol (Table~\ref{M-tab:protocol}). Each benefit commonly attributed to Mapper is paired with a test and a simpler control that could produce the same result. The framework includes a fixed reference graph onto which new profiles are placed, each with a label and a confidence score, enabling measurement of trajectories and transitions. This is an evaluation design rather than a new algorithm; the code is available from the corresponding author on request and can be reused for any behavior recorded as repeated events.
    
\item An assessment of when the topological view adds value and when it does not. Simpler tools matched Mapper on prediction, early warning,  targeting, and the ranking of users between groups: Mapper's uncertainty differed from a Gaussian mixture's, but label entropy among nearest neighbors, without the graph, reproduced it. The graph also displays which groups border one another, a view we did not test against a control. Based on these results, we offer recommendations on the types of data for which Mapper is worth using.
  
\end{enumerate}

The first contribution is the main one: this is primarily a study of charging behavior. The second and third show how much of it depends on the topological method, and we do not present Mapper as a better clustering method than the alternatives.

Section~\ref{M-sec:related} reviews related work, Section~\ref{M-sec:methods} describes the data and methods, Section~\ref{M-sec:results} presents the results, Section~\ref{M-sec:discussion} discusses implications and limitations, and Section~\ref{M-sec:conclusion} concludes. Robustness and sensitivity analyses are reported in the Supplementary Material.

\section{Related Work}
\label{M-sec:related}

\subsection{Segmentation of EV charging behavior}

Large-scale charging datasets now allow charging behavior to be inferred directly from observed sessions rather than from travel surveys. The ACN dataset, collected at Caltech and the Jet Propulsion Laboratory (JPL), is one of the few openly available sources of session-level workplace charging records \citep{lee2019acndata}. It was released with a framework for adaptive scheduling of large charging networks \citep{lee2021acn}, and the accompanying analysis emphasized the long dwell times and flexibility that characterize workplace charging. Subsequent work has documented workplace charging across many US office sites and distinguished between casual and habitual users \citep{asensio2021workplace}.

Clustering remains the dominant approach for converting these records into behavioral groups (Table~\ref{M-tab:prior}). \citet{helmus2020typology} combined Gaussian mixture clustering of 4.9 million public charging sessions in the Netherlands with user-level partitioning around medoids, identifying 13 session types and nine user types. \citet{khaleghikarahrodi2023patterns} used K-means to cluster 608 frequent users of a statewide US public network and reported four user types. \citet{nazari2024uncovering} clustered JPL sessions from the ACN data by connection time, session duration, and delivered energy, using an intersection-based algorithm, K-means, and Ward linkage, and identified four user groups with distinct charging times and energy demands. Using ACN data from JPL, \citet{nespoli2023userclustering} clustered sessions by arrival time and connection duration with OPTICS and then used the resulting groups to forecast charging demand; \citet{genov2024flexibility} compared Gaussian mixture clustering of ACN sessions with tree-based models for forecasting charging flexibility. Related studies have quantified flexibility in EV charging \citep{sadeghianpourhamami2018flexibility}, characterized regional charging demand from monitored sessions \citep{xydas2016datadriven}, and attributed variation in connection times at urban charging stations to parking- and charging-related factors \citep{wolbertus2018fully}. Reviews situate clustering alongside scheduling and forecasting \citep{alogaili2019review} and conclude that infrastructure planning still relies on simplistic assumptions about charging behavior \citep{patil2023review}. Table~\ref{M-tab:prior} highlights the gap this work addresses. Existing segmentations either assign each session or user to a single group or provide session-level membership probabilities under a parametric model; they do not represent users between groups using the local structure of the data, do not track users over time on a fixed map, and rarely test the segmentation on a second dataset or against a simpler control.

\begin{table}[t]
\centering
\footnotesize
\caption{Data-driven segmentation of EV charging behavior: selected studies and this study. Entries describe the analysis as reported in each study; ``--'' means that the element was not part of the reported analysis.}
\vspace{12pt}
\label{M-tab:prior}
\begin{adjustbox}{max width=\textwidth}
\begin{tabular}{>{\raggedright\arraybackslash}p{3.2cm}>{\raggedright\arraybackslash}p{2.6cm}>{\raggedright\arraybackslash}p{1.5cm}>{\raggedright\arraybackslash}p{2.7cm}>{\raggedright\arraybackslash}p{2.2cm}>{\raggedright\arraybackslash}p{1.7cm}>{\raggedright\arraybackslash}p{2.0cm}}
\hline
Study & Data & Unit & Method & Users between groups & Users followed over time & Further datasets or controls \\
\hline
\citet{helmus2020typology} & 4.9 million public sessions, Netherlands & Sessions and users & Gaussian mixture (sessions), PAM (users) & Session-level probabilities; hard user types & -- & -- \\
\citet{khaleghikarahrodi2023patterns} & 58,273 events, 68 public stations, US & 608 frequent users & K-means & Hard & -- & -- \\
\citet{nespoli2023userclustering} & ACN (JPL) sessions & Sessions & OPTICS on arrival and duration & Hard & -- & Used for forecasting \\
\citet{nazari2024uncovering} & ACN (JPL) sessions & Sessions & Intersection-based clustering, K-means, Ward & Hard & -- & Classifiers trained on the clusters \\
\citet{genov2024flexibility} & ACN sessions & Sessions & Gaussian mixture vs tree-based models & Session-level probabilities & -- & Model comparison for forecasting \\
This study & ACN (656 users); Palo Alto (2,921); South Korea (956) & Users & Mapper, graph-constrained Ward & Confidence from shared local clusters; compared with a Gaussian mixture & Quarterly, on a fixed graph & Two further datasets; claim-by-claim controls \\
\hline
\end{tabular}
\end{adjustbox}
\end{table}

\subsection{Mapper and topological data analysis}

Topological data analysis (TDA) characterizes the ``shape'' of data using methods from algebraic topology \citep{carlsson2009topology}. Two widely used tools are persistent homology, which tracks features such as connected components and loops across scales \citep{edelsbrunner2002persistence}, and the Mapper algorithm \citep{singh2007mapper}. Mapper maps observations through a lens function, covers the lens range with overlapping intervals, clusters points within each interval, and links clusters that share observations. The resulting graph preserves local similarity while making visible how regions of the data connect. Mapper has been especially useful when conventional clustering masks continuous variation, for example in identifying a breast-cancer subgroup \citep{nicolau2011breast}, in applications spanning several domains \citep{lum2013shape}, and in studying transitions between brain states \citep{saggar2018brain}; a recent review surveys applications across many fields \citep{madukpe2026mapperreview}. Because the output depends on the lens, the cover, and the clustering algorithm, we follow \citet{carriere2018mapper} in treating parameter choice and confidence assessment as central, motivating our sensitivity analyses.

\subsection{Soft membership and the validation of discovered groups}

A standard alternative to a hard partition is model-based clustering with Gaussian mixtures, which assigns each observation a posterior membership probability under an assumed parametric form for the groups \citep{fraley2002model}. Mapper induces overlap differently—through shared membership in local clusters—so the two representations need not coincide; we therefore compare them directly. Validating groups discovered without labels remains challenging. Internal indices, including the silhouette coefficient \citep{rousseeuw1987silhouette}, the Davies--Bouldin index \citep{davies1979cluster}, and the Calinski--Harabasz index \citep{calinski1974dendrite}, often disagree on the number of groups, and tests of differences between clusters on the variables used to construct them are biased toward significance \citep{gao2024selective}. Stability under resampling provides a more informative diagnostic \citep{hennig2007stability}, and recent guidance on benchmarking in cluster analysis recommends comparing new methods with simple alternatives under controlled conditions \citep{vanmechelen2023benchmarking}. Our claim-audit protocol applies this principle to the specific benefits claimed for Mapper.

\section{Methods}
\label{M-sec:methods}

\subsection{Dataset}

We analyzed charging-session records from the public Adaptive Charging Network (ACN) dataset \citep{lee2019acndata}, collected at workplace charging facilities at the California Institute of Technology (Caltech) and the Jet Propulsion Laboratory (JPL). The raw dataset contains 65,062 sessions recorded between 25 April 2018 and 14 September 2021 (31,424 at Caltech and 33,638 at JPL). The Caltech garage is publicly accessible, whereas the JPL facility is restricted to employees. Each record reports connection, charging-completion, and disconnection timestamps, along with delivered energy.  Because ACN is an adaptive charging network, the charging-completion timestamp marks when the vehicle stopped drawing current, not necessarily a full battery: charging can also end once the energy a driver requested has been delivered, and the scheduler can lower a vehicle's charging rate when vehicles compete for capacity. Vehicles with small onboard chargers draw low power throughout. Idle time therefore measures connected time without charging rather than time spent fully charged. To separate driver behavior from scheduling, we used the inputs that drivers enter in the ACN application, the requested energy and the stated departure time, which were available for 99.9\% of the sessions of covered users. For each such session, we compared the actual with the stated departure, split idle time into the part before and the part after the stated departure, and recorded whether at least 95\% of the requested energy was delivered (Supplementary Section~\ref{S-supp:driver_inputs}). Timestamps were parsed as Coordinated Universal Time (UTC) and converted to local time (America/Los\_Angeles, including daylight saving time) before deriving any time-of-day variables. We defined connection duration as disconnection minus connection time, charging duration as charging-completion minus connection time (a charging window that may include pauses or reduced rates set by the scheduler, not cumulative active charging time), and idle duration as disconnection minus charging-completion time. Negative charging or idle durations shorter than five minutes, attributable to timestamp rounding, were set to zero. Sessions missing a charging-completion time or exhibiting a larger negative duration were removed. After cleaning, 60,965 sessions remained.

User identifiers are available only when drivers used the ACN mobile application, covering 44,661 of the 60,965 cleaned sessions. Because identifiers are site-specific, we defined the analytical unit as a campus-specific user profile. Of 970 profiles, we excluded those with fewer than five valid sessions to limit the influence of unstable behavioral estimates. The resulting analytical dataset includes 656 profiles (394 at JPL and 262 at Caltech), representing 44,081 sessions; the median profile comprises 36 sessions (interquartile range 13–91). The archetypes therefore describe identifiable, regular users rather than every driver. Sessions without an identifier were mostly at the public Caltech garage (91\%), where only 49\% of sessions carried an identifier against 96\% at JPL, and they were shorter (median connection 4.2~h against 7.1~h), started later (10:49 against 08:41), and delivered less energy (5.6 against 10.3~kWh) than the sessions analyzed (Supplementary Table~\ref{S-tab:selection}). Idle time nevertheless took a similar share of connected time in every group: 44.8\% of all cleaned sessions, 45.1\% of the sessions analyzed and 43.9\% of sessions without an identifier. The headline idle share is therefore not an artifact of the selection, whereas the archetypes apply to identifiable, regular users.

\subsection{Behavioral Representation}

We aggregated sessions into user profiles to characterize longer-term behavior and to prevent highly active users from dominating the analysis. Each profile was summarized by nine behavioral descriptors (Table~\ref{M-tab:behavioral_features}). Seven descriptors are medians of session-level variables: delivered energy, connection duration, charging duration, idle duration, average charging power, charging ratio, and local arrival hour. Average charging power was computed as delivered energy divided by charging duration, and the charging ratio as charging duration divided by connection duration. The remaining two descriptors are within-profile standard deviations of local arrival hour and delivered energy, capturing behavioral regularity. Medians were used because the session-level variables were skewed and occasionally exhibited extreme values.

To limit redundancy, we examined pairwise Spearman correlations among candidate descriptors. The idle ratio was omitted because it is the complement of the charging ratio. We retained connection, charging, and idle duration together because, at the profile level, their medians are not additive; moreover, these durations distinguish behaviors that the ratio alone cannot (e.g., a short visit with no idle time versus a long stay with a long idle period). Charging frequency (sessions per active week, computed between a profile's first and last session) was not used to construct the representation and was instead reserved as an external variable for interpreting the archetypes. All nine descriptors were standardized via z-score normalization. Arrival time was treated as a linear rather than circular variable because 98\% of sessions with a user identifier began between 05:00 and 21:15 and fewer than 0.5\% began before 04:00; thus, the midnight wrap-around affects almost no sessions.

\begin{table}[t]
\centering
\caption{Behavioral descriptors used to construct campus-specific user profiles.}
\vspace{12pt}
\label{M-tab:behavioral_features}

\renewcommand{\arraystretch}{1.25}

\small
\setlength{\tabcolsep}{4pt}
\begin{tabular}{>{\raggedright\arraybackslash}p{3.4cm} >{\raggedright\arraybackslash}p{4.7cm} >{\raggedright\arraybackslash}p{2.4cm} >{\raggedright\arraybackslash}p{1.0cm}}
\hline
\textbf{Behavioral descriptor} &
\textbf{Behavioral interpretation} &
\textbf{Aggregation} &
\textbf{Unit} \\
\hline

Charging energy
&
Typical energy demand per charging session
&
Median
&
kWh
\\

Connection duration
&
Typical total parking duration while connected
&
Median
&
h
\\

Charging duration
&
\leavevmode  Typical time from connection to the end of charging
&
Median
&
h
\\

Idle duration
&
Typical parking time after charging completion
&
Median
&
h
\\

Charging power
&
Typical charging intensity
&
Median
&
kW
\\

Charging ratio
&
\leavevmode  Fraction of connection time before charging ended
&
Median
&
--
\\

Arrival hour
&
Typical charging start time
&
Median
&
hour
\\

Arrival-hour variability
&
Consistency of charging arrival schedule
&
Std.\ deviation
&
hour
\\

Charging-energy variability
&
Consistency of charging energy demand
&
Std.\ deviation
&
kWh
\\

\hline
\end{tabular}

\smallskip
\parbox{\linewidth}{\footnotesize  Note: Charging-window duration was defined as the elapsed time between connection and the final recorded current draw. This interval may include waiting or interruptions and should not be interpreted as cumulative active charging time. Charging power and charging ratio are therefore averages over this window.}
\end{table}

\subsection{Mapper-Based Topological Representation}
\label{M-sec:mapper}

We used Mapper \citep{singh2007mapper} to construct a graph representation of the user-level behavioral space. Rather than assigning each observation to a single cluster, Mapper yields a network of overlapping local clusters (nodes): users in shared regions of the space may appear in multiple nodes, and edges encode adjacency between local regions. We projected the standardized nine-dimensional matrix onto a two-dimensional lens via principal component analysis (PCA); the first two components explained 37.4\% and 31.4\% of the variance (68.8\% total). A linear PCA lens was preferred to nonlinear alternatives because its axes can be read in terms of the descriptors, it is deterministic and is refitted in the same way for the historical graph and the replications, and two components already captured most of the variance; the clustering inside each cover element uses all nine descriptors, so the lens only decides which users are compared with each other. The lens was partitioned into overlapping rectangular intervals, and DBSCAN \citep{ester1996dbscan} was run within each non-empty cover element using the original standardized nine-dimensional vectors. We connected two nodes if they shared at least one user profile. Profiles labeled as noise in every cover element that contained them are absent from the graph; we analyzed these uncovered profiles separately (Section~\ref{S-sec:coverage_method}). All Mapper computations used KeplerMapper \citep{vanveen2019keplermapper}. Mapper parameters were selected by a fixed rule over 75 combinations of cover resolution, overlap, and DBSCAN radius: among the configurations that (i) covered at least 85\% of profiles and (ii) produced a single connected graph, we chose the configuration with the largest number of nodes.  Among graphs that cover at least 85\% of users and stay in one piece, the one with the most nodes shows the most local detail, which the boundary and transition analyses need; only four of the 75 configurations met both conditions, and the archetypes from the others are compared with the selected ones in Supplementary Section~\ref{S-supp:mapper_grid}. This rule yielded 15 intervals per dimension, 50\% overlap, and $\varepsilon = 1.3$ (Supplementary Section~\ref{S-supp:mapper_grid}).

\subsection{Behavioral Archetype Discovery}
\label{M-sec:archetype_method}

Archetypes were inferred by clustering Mapper nodes rather than individual users. For each node, we defined a representative profile by taking the median of each of the nine descriptors across users assigned to that node. These node profiles were standardized and clustered with Ward's agglomerative hierarchical clustering \citep{ward1963}, while enforcing connectivity in the Mapper graph: merges were permitted only between nodes linked by an edge or between clusters that already contained adjacent nodes. Consequently, each archetype is a connected region of the Mapper graph by construction, not merely a set of feature-similar but topologically separated nodes. Ward clustering produces a hierarchy, so solutions with different numbers of archetypes are nested. We evaluated candidate solutions with two to eight archetypes using the silhouette coefficient \citep{rousseeuw1987silhouette}, the Davies--Bouldin index \citep{davies1979cluster} and the Calinski--Harabasz index \citep{calinski1974dendrite} computed on the node profiles, and by their stability under resampling (Section~\ref{M-sec:stability_method}).
\subsection{User-Level Archetype Assignment}
\label{M-sec:assignment_method}

Behavioral analyses were performed at the user level. Because a user can belong to several nodes that fall in different archetypes, each covered user was assigned to the archetype receiving the most votes across their node memberships. Ties were resolved by a nearest-centroid rule: archetype centroids were estimated in the standardized nine-dimensional space from users with an unambiguous majority, and a tied user was assigned to the nearest centroid among the tied archetypes only. An assignment confidence score was computed as the proportion of a user's node memberships supporting the assigned archetype. A value of 1.0 indicates unanimous membership, whereas lower values identify users near archetype boundaries. We call a covered user a \emph{boundary user} when this score is below 1.0, that is, when the user belongs to nodes of more than one archetype. The score depends on the mapper settings: more intervals or a larger overlap place each user in more nodes, and a larger DBSCAN radius merges local clusters, so the share of boundary users reflects the resolution of the graph as well as the data (Section~\ref{M-sec:pa_results}). It is used to rank users within one graph, not as a probability.  Because a user belongs to few nodes (median four), the score takes few distinct values; in the selected graph these are 1, 0.75, 0.67 and 0.5. AUCs computed from it count tied users as one half, which equals the average over random orderings of the ties (Supplementary Section~\ref{S-supp:ties}). Uncovered profiles were assigned to the nearest archetype centroid for descriptive completeness, but they were excluded from the statistical comparisons.

\begin{figure}[t]
    \centering
    \includegraphics[width=\textwidth]{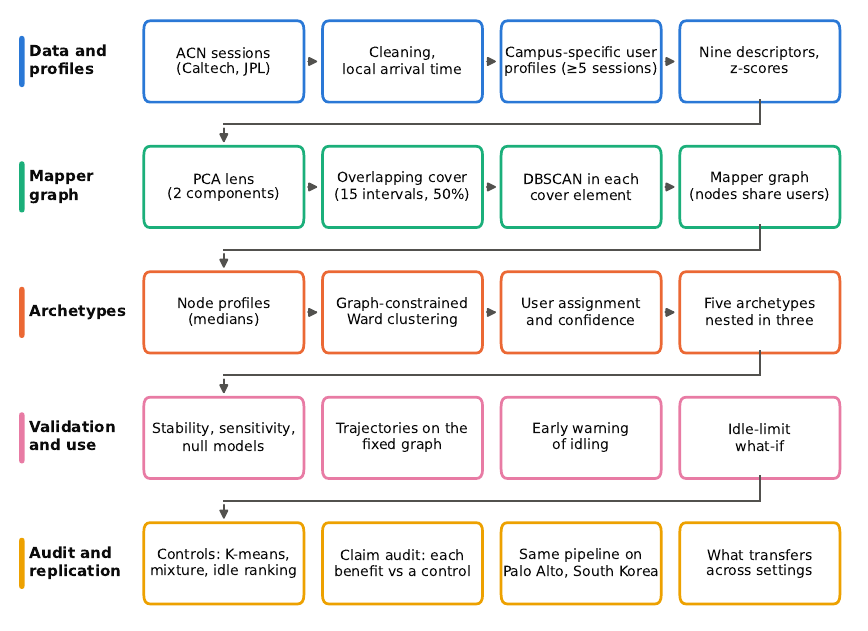}
    \caption{Overview of the framework: user profiles are built from sessions, summarized by a Mapper graph, grouped into archetypes that are connected regions of the graph, and then validated, followed over time and used in an idle-limit analysis. Each quantitative claim is tested against a simpler control (claim audit), and the unchanged pipeline is applied to two further datasets to see which findings transfer.}
    \label{M-fig:methodology_framework}
\end{figure}

\subsection{Validation Framework}
\label{M-sec:validation_method}

\label{M-sec:stability_method}
The complete pipeline (standardization, PCA lens, Mapper graph, archetype clustering and user assignment) was rerun on 50 random subsamples, each containing 80\% of the profiles. For each subsample, agreement with the full-data labels was measured by the Adjusted Rand Index (ARI) \citep{hubert1985ari} over the users covered in both runs. The same subsamples were clustered directly with K-means for the same number of clusters, providing a reference level of stability.  Because the users that Mapper leaves uncovered are the least regular, the K-means agreement was computed on the same users covered in both runs; as a second like-for-like comparison, Mapper was also scored on all users, with users uncovered in either run assigned to that run's nearest archetype centroid. This was repeated for three to six archetypes. For the five-archetype solution, the 20\% of profiles left out of each subsample were standardized with the subsample's scaling parameters and assigned to the nearest subsample archetype centroid. Their ARI against the full-data labels measures how well archetypes learned from one set of users describe users not used to build them.

Further checks, described in Supplementary Section~\ref{S-supp:methods}, covered 75 Mapper parameter settings and minimum thresholds of 5, 10 and 20 sessions per profile; descriptive Kruskal--Wallis comparisons of the descriptors across archetypes; a persistent-homology test of the profiles against two null models; a comparison of covered and uncovered profiles and of users whose memberships span archetypes; and a rerun on sessions before March 2020. The split between the two short-stay archetypes was also checked across the Mapper settings near the selected one and without clustering (Section~\ref{M-sec:trajectory_method}). The covered users were also clustered with K-means, Ward clustering and DBSCAN on the same standardized descriptors.

Because the main claimed benefit of Mapper is soft, overlapping membership, we also compared it with the most common soft-membership alternative, a Gaussian mixture model (GMM) with full covariance, fitted to all 656 standardized profiles; the five-component model was matched to the archetypes by maximum overlap. The comparison covered each property claimed for Mapper: stability, the users flagged as uncertain (Mapper confidence below 1, GMM largest posterior below 0.9; because these thresholds are not on the same scale, also the same number of most uncertain users from each method), the labels of the 77 users outside the graph, the pairs of groups that share users and whether they anticipate later moves, the midday versus afternoon contrast, and the prospective shared endpoints (details in Supplementary Section~\ref{S-supp:gmm_detail}). Because neither score can be checked against true boundary membership, we also asked what each score tracks, using independent evaluation measures related to ambiguity that neither method used. None of them is ground truth for a behavioral boundary, so they can show what each score reflects but cannot validate boundary membership. The measures are the imprecision of a user's profile (the mean distance of 100 bootstrap profiles, built by resampling the user's sessions, from the observed profile); the within-user standard deviations of idle and connection time, which are not among the nine descriptors; and the mean change of the descriptor profile between consecutive quarters. For each measure we report the Spearman correlation with each method's uncertainty and the AUC for identifying the top quarter of users, with a paired user-level bootstrap interval for the difference (Supplementary Section~\ref{S-supp:revision}).  Two further controls test whether the Mapper score needs the graph at all. The first is the entropy of the archetype labels among a user's ten nearest covered neighbors in the descriptor space, which uses the Mapper labels but not the graph; the second is a random score, whose AUC over 2{,}000 draws gives a floor that an informative score must exceed. The like-for-like comparison of uncertain users takes the 164 most uncertain users of each score (ties broken at random) and compares their overlap with the overlap expected by chance.

\textit{Operational indicators.} To relate the archetypes to infrastructure use, all sessions of the covered users were labeled with their user's archetype. For each archetype, we computed its share of users, connected port-hours, idle port-hours and delivered energy, and the fraction of its own connected time spent idle.  Because A5 is defined partly by median idle time, its share of idle time is partly built in. The concentration of idle time was therefore also measured without archetypes, by the Gini coefficient and the Lorenz curve of idle port-hours per user, and in the idle-limit analysis the long-dwell archetype was compared in sample with rankings of users by idle port-hours and by median idle time, with the same number of users.

\subsection{Archetype Trajectories over Time}
\label{M-sec:trajectory_method}

The archetypes above describe each user over the whole study period. To see how behavior changes, we also built profiles for shorter time windows and placed them on the same Mapper graph, so that every window is read against one fixed map of the behavioral space.

\textit{Window profiles.} For each calendar quarter from the fourth quarter of 2018 to the third quarter of 2021, a profile was computed for every user with at least five sessions in that quarter, using the same nine descriptors. Window profiles were standardized with the means and standard deviations of the full-period profiles, so that all windows share one scale.

\textit{Placement on the reference graph.} A window profile is not a member of any node, so it was placed through its ten nearest covered full-period profiles in the standardized descriptor space. Each neighbor contributes one vote per node it belongs to; the profile receives the archetype with the most votes, and its confidence is the share of votes for that archetype, as in Section~\ref{M-sec:assignment_method}. Its position on the graph (its home node) is the node of that archetype that appears most often among the neighbors' memberships. Applied to the full-period profiles themselves with leave-one-out, this rule recovered the original archetype for 94.3\% of users.

\textit{Transitions.} For users active in two consecutive quarters, we recorded the archetype in each and the shortest-path distance in edges, between the two home nodes on the Mapper graph. The main analysis uses the five quarter-to-quarter steps before the COVID-19 shutdown (fourth quarter of 2018 to first quarter of 2020). Persistence was compared with the chance level implied by the origin and destination archetype shares. The difference between the two short-stay archetypes in how often their users move to long-dwell idling was tested with Fisher's exact test and, because a user contributes several transitions, with a permutation test that shuffles origin archetypes among users and a user-level bootstrap interval for the difference in rates. We also counted the distinct users who made each move. To check that the contrast does not depend on the archetypes themselves, it was repeated without clustering: quarterly profiles with a median connection time below 6~h were split by median arrival before or after 12:30 (12:00 and 13:00 as sensitivity checks), and the outcome was either placement in A5 in the next quarter or a long-dwell profile defined directly from the descriptors (median connection at least 6~h and median idle time at least 3~h).  Because A3 users lie farther from the long-dwell archetype than A4 users, the contrast could reflect distance alone. Each transition from A3 was therefore matched, one-to-one and without replacement, to the transition from A4 whose quarterly profile was equally far from the A5 centroid in the standardized descriptor space (caliper 0.25 standard deviations of the distance), and the matched rates were compared with Fisher's exact test and the user-level permutation test. To test whether behavioral change is local on the graph, the graph distances were compared with a null distribution obtained by shuffling the destination nodes among users within each quarter pair (1{,}000 permutations). Because gradual change in the descriptors would make change local in any reasonable geometry, this test alone does not show that the graph adds anything; a comparison across geometries is described below.

\textit{Early warning.} To test whether the graph signals who will take the midday pathway, transitions that start in A4 were scored by the share of A5 votes in the user's placement, that is, among the node memberships of the ten nearest covered profiles, and by the graph distance from the user's home node to the nearest A5 node. The outcome was a move to A5 in the next quarter. Because a user contributes several transitions, the contrast between profiles with and without A5 votes was tested with a logistic model estimated by generalized estimating equations, with users as clusters (exchangeable correlation, robust standard errors). Each signal was compared, by AUC with a paired user-level bootstrap, with four simpler signals: the share of A5 labels among the same ten neighbors (the same neighbors without the graph), the posterior of the long-dwell component of a five-component Gaussian mixture, the Euclidean distance to the A5 centroid, and the user's current median idle time. The test was run on the full-period graph and on the historical graph of the prospective test described below. Finally, we tested whether users whose full-period membership spans more than one archetype (confidence below 1.0) switch archetypes more often, using the Mann--Whitney $U$ test on each user's share of transitions that changed archetype.

\textit{Prospective test and comparison with K-means.} Because the reference graph above is built from full-period profiles, the trajectory analysis is retrospective. We therefore refitted the full pipeline to profiles from sessions before 1 July 2019 and placed quarterly profiles from the third quarter of 2019 to the first quarter of 2020 on this historical graph. Placement confidence was used to predict a change of archetype in the next quarter, summarized by the area under the ROC curve (AUC) with user-level bootstrap intervals. As a conventional baseline, K-means with five clusters was fitted to the same historical profiles, and its centroid margin and neighbor label share were evaluated in the same way. Because each method's switching is defined by its own groups, all scores were also evaluated against two endpoints shared by both methods: a rise of at least 1~h in median idle time and a change of the descriptor profile in the top quarter of all changes. Details are given in Supplementary Section~\ref{S-supp:prospective_method}.

\textit{Replication of the feeder pattern.} The comparison of the two short-stay archetypes was repeated on the historical graph. Historical archetypes with a median connection time below 6~h were treated as short-stay groups, and their rates of moving into the historical long-dwell archetype in the test quarters were compared with Fisher's exact test and with the permutation test that keeps each user's transitions together. Locality was also measured in three other geometries, and the COVID-19 shutdown was analyzed as a natural experiment; they are described in Supplementary Sections~\ref{S-supp:locality_method} and~\ref{S-supp:covid_method}.

\subsection{Idle-Limit What-If Analysis}
\label{M-sec:policy_method}

To translate the archetypes into an operating decision, we simulated an idle limit: after charging completes, a driver has a grace period $g$ to unplug, and any idle time beyond $g$ is removed. This represents an idle fee, a move-your-vehicle notification, or a valet service with full compliance; because the freed time is summed over sessions, results for partial compliance scale linearly with the compliance rate. Uniform partial compliance therefore leaves the share recovered by a targeted limit unchanged. Because heavy idlers may be the least willing to comply, we also let compliance fall linearly with a user's rank on median idle time, from 100\% for the least idle user to 75\%, 50\% or 25\% for the most idle. The limit was applied to (i) all covered users, (ii) each archetype alone, and (iii) 200 random sets of covered users with the same size as the long-dwell archetype, which separates the value of targeting from the value of simply reaching more users. For the random sets, we report the mean and the 5th to 95th percentile range. Grace periods of 0.5, 1 and 2~h were considered.

The freed port-hours matter most when a site is busy. Port occupancy was computed at one-minute resolution from all sessions, including those without a user identifier, and an interval of 15 minutes was labeled busy when its mean occupancy was at least 80\% of the site's ports (54 at Caltech and 52 at JPL). Busy intervals were defined from the observed occupancy, and the simulation does not model drivers who would use the freed ports, so freed port-hours are an upper bound on the capacity made available.  Because the busy intervals include the idle vehicles that the limit removes, a residual-occupancy sensitivity scenario was also computed: occupancy was recomputed after the limit, and only freed time in intervals that would still be busy was counted. This scenario is not a lower bound on additional charging demand served, which the data cannot measure. We distinguish three quantities: freed port-hours, the idle time removed, which the simulation measures; capacity made available, the freed port-hours at times when other drivers needed a port, which it bounds from above through the busy intervals; and realized utilization, the charging sessions actually added, which would require data on unmet demand and is not estimated. Port counts, other thresholds, and a lower Caltech capacity are described in Supplementary Section~\ref{S-supp:busy_detail}.

\textit{Out-of-sample targeting comparison.} To compare targeting rules fairly, every rule selected users from sessions before 1 July 2019 only, and the potential busy-time relief of a 1~h limit was evaluated on sessions from July 2019 to February 2020, before the COVID-19 shutdown. The rules were the long-dwell archetype of the historical Mapper graph, whose size set a common budget of users; K-means rules that take one cluster or score users by soft cluster membership weighted by the clusters' historical idle time (a K-means idle-risk score); rankings of users by historical idle port-hours or median idle time; and 500 random sets of the same size. Busy intervals were recomputed from the observed occupancy of the evaluation period, and uncertainty was estimated with a day-level bootstrap (2{,}000 resamples), which also gives paired intervals for the difference between each rule and the Mapper selection. The rules are defined in full in Supplementary Section~\ref{S-supp:targeting_method}.

\subsection{External Replication on Other Charging Data}
\label{M-sec:pa_method}

To test which findings depend on the ACN workplace setting, the pipeline was applied without change to public charging records from the City of Palo Alto, California \citep{paloalto2021ev}, using sessions from 1 January 2018 to 29 February 2020 at city-operated stations. Each record has a driver identifier, start time, connection duration, charging time and energy, so idle time is the connection duration minus the charging time. Cleaning rules, the five-session minimum, the nine descriptors, and all Mapper and clustering settings were the same as for ACN, and nothing was tuned on the new data. We repeated the choice of the number of groups, subsample stability, the mixture comparison, quarterly transitions, the early-warning contrast (retrospective and prospective on a graph built from sessions before 1 July 2019), the idle-limit what-if against 200 random sets of the same size, and the placement of Palo Alto profiles on the fixed ACN graph. Palo Alto has no midday short-stay group, so the early-warning population differs from ACN. The settings were kept fixed, rather than re-selected with the ACN rule, so that the replication tests whether the analysis transfers without being refitted to the new data; re-selected settings are reported as a sensitivity check. Full details are in Supplementary Section~\ref{S-supp:pa_detail}.

A third dataset, from a commercial charging operator in South Korea \citep{baek2024dataset}, extends the replication to another country. It contains 72{,}856 sessions from October 2021 to September 2022 by 2{,}337 users at 2{,}119 chargers across 14 site types, including apartments, hotels, resorts, companies and public sites, with a user identifier, start and end times, duration, and energy. Each session has a single end time, and slow chargers delivered a near-constant power until that time (interquartile range 5.6 to 6.8~kW), so the end time marks the end of charging, and idle time is not recorded. The two idle-based descriptors (median idle time and charging ratio) were therefore dropped, and the pipeline was applied to the remaining seven descriptors with all other settings fixed to profiles with at least five sessions. Sessions with a non-positive duration or energy, or an implied power above 350~kW, were removed. Because idle time is missing, this dataset tests only the structural and representational findings: the graph, the number of groups, stability, the contrast with a Gaussian mixture, and persistence over quarters. Because fast and slow chargers differ strongly in power, the analysis was repeated on sessions at slow chargers only.

\subsection{Claim-Audit Protocol}
\label{M-sec:protocol_method}

The analyses above are organized as a protocol (Table~\ref{M-tab:protocol}). For each benefit commonly attributed to Mapper, the protocol states the test that would support it and a simpler control that could produce the same result: random or permuted data for the existence of structure, conventional and probabilistic clustering for the groups and their uncertainty, other geometries for locality, a graph built from earlier data for transitions, simpler signals for early warning, simple selection rules for operational value, and a second, independent dataset for whether the findings transfer. A claim is retained as a contribution of the topological representation only if it survives its control, which we define as follows. For a claim of performance (prediction, early warning, targeting), Mapper must do better than the control, with a paired confidence interval that excludes zero; a tie means the finding holds but is not specific to Mapper. For a claim of representation (structure, groups, boundary users), the Mapper result must hold under its null or resampling control and must differ from what the simpler method gives; it must also do better than a random score on at least one independent measure, and it must not be reproduced by the closest analysis that does without the graph (for boundary users, the label entropy among nearest neighbors). A result that differs from the simpler method but fails either of these two conditions is not specific to Mapper. Surviving in this second sense shows that Mapper provides a different view of the data, not that this view is more accurate, because no ground truth is available for group membership. The protocol is independent of the application, and the accompanying code implements every step.

\textit{Multiple testing.} The ten confirmatory tests of the behavioral findings (the midday and afternoon contrast, its prospective, clustering-free and distance-matched versions, the early-warning contrasts, locality, the switching of boundary users and the change after the shutdown) were corrected with the Holm method (Supplementary Section~\ref{S-supp:holm}); all other tests are exploratory and are reported without correction.

\begin{table}[!htbp]
\centering
\footnotesize
\caption{Claim-audit protocol for topological segmentation of behavioral data, with the outcome in this study. Each claim commonly made for Mapper, and the transfer of the findings, is paired with a test and with a simpler control that could explain the same result. Verdicts follow the rule in Section~\ref{M-sec:protocol_method}: ``Holds'' means the claim survives its control; ``Not specific'' means the result holds but a simpler method reproduces it; ``Does not hold'' means the result itself is not supported. The last row tests whether the findings transfer and is not one of the eight claims about Mapper.}
\vspace{8pt}
\label{M-tab:protocol}
\begin{adjustbox}{max width=\textwidth}
\begin{tabular}{>{\raggedright\arraybackslash}p{2.7cm}>{\raggedright\arraybackslash}p{3.8cm}>{\raggedright\arraybackslash}p{3.6cm}>{\raggedright\arraybackslash}p{3.4cm}>{\raggedright\arraybackslash}p{2.2cm}}
\hline
Claim & Test & Control & Outcome here & Verdict \\
\hline
The structure is real & 75 parameter settings; 50 subsamples; held-out users; persistent homology & Column-permutation and Gaussian nulls; K-means stability & One connected structure; no persistent loops; moderate stability (ARI 0.63) & Holds \\
Groups are interpretable & Graph-constrained archetypes and their descriptor profiles & K-means, Ward, DBSCAN, Gaussian mixture & Supported: short stays split by time of day, not energy & Holds \\
Boundary users are identified & Confidence score from shared node memberships; independent evaluation measures (not ground truth) & Gaussian-mixture posterior; K-means margin; kNN label entropy; random score &  Differs from the mixture but is reproduced without the graph (kNN entropy: 93 of 164 uncertain users shared, equal AUCs); near the random floor &  Not specific \\
Uncertainty anticipates change & AUC on later quarters, graph built from earlier data & Same endpoints for K-means and mixture scores & Flags unstable labels; does not predict behavior change & Does not hold \\
Change is local & Graph distance against a shuffle null & Descriptor space, PCA lens, kNN graph & Holds, not specific to Mapper & Not specific \\
Transition patterns exist & Midday vs afternoon short stays into long-dwell idling & Historical graph; mixture labels; split by arrival time without clustering & Replicated; holds without clustering; not specific to Mapper & Not specific \\
Early warning & A5 vote share among midday short-stay users & Neighbor labels, mixture posterior, centroid distance, idle time & Works (AUC about 0.7); simpler signals match it & Not specific \\
Operational value & Idle-limit what-if; selection before, evaluation after July 2019 & Random sets; idle-time ranking, in and out of sample; K-means idle-risk score; thresholds & Targeting matters; Mapper ties simple rules  out of sample & Not specific \\
Findings transfer to another setting & Same pipeline on public charging in Palo Alto and on a commercial operator in South Korea; placement on the ACN graph & Random sets; Gaussian mixture; current idle time & Uncertainty contrast replicates in Palo Alto and weakly in South Korea; idle concentration, targeting and early warning (also prospectively) in Palo Alto; archetypes and midday pathway do not & Transfer test, not a Mapper claim \\
\hline
\end{tabular}
\end{adjustbox}
\end{table}

\section{Results}
\label{M-sec:results}

\subsection{Mapper Graph and Archetypes}

\begin{figure}[!htbp]
    \centering
    \includegraphics[width=\textwidth]{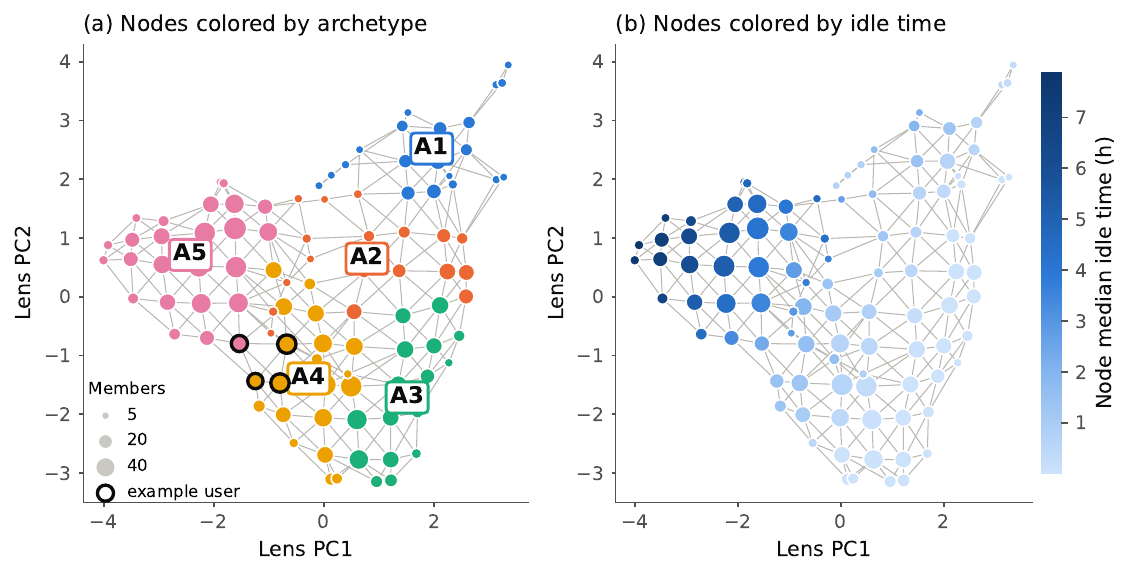}
    \caption{Mapper graph of the user profiles (99 nodes, 312 edges, 88.3\% coverage). Each node is placed at the mean PCA-lens position of its members and sized by the number of members (legend in panel a). (a) Nodes colored by archetype; labels mark each archetype's center, and black outlines mark the four nodes of the user discussed in Section~\ref{M-sec:robust_results}. (b) Nodes colored by the median idle duration of their members.}
    \label{M-fig:mapper_graph}
\end{figure}

The 656 user profiles span a wide range of charging behavior. The median profile delivered 11.2~kWh per session, remained connected for 6.0~h and was idle for 1.2~h of that time (Supplementary Table~\ref{S-tab:descriptives}). Only four of the 75 configurations covered at least 85\% of profiles, and all four formed a single connected graph. The selected configuration (15 intervals per dimension, 50\% overlap, $\varepsilon = 1.3$) produced a graph with 99 nodes and 312 edges that covered 579 of the 656 profiles (88.3\%). Figure~\ref{M-fig:mapper_graph} shows the graph with node positions given by the mean lens coordinates of their members. The graph forms one connected structure with a dense core and three extended branches rather than separate islands (Fig.~\ref{M-fig:mapper_graph}a). Idle time varies smoothly across it, from near zero in the lower right to more than 6~h per session in the upper left branch (Fig.~\ref{M-fig:mapper_graph}b). This gradient indicates that charging behavior changes gradually across the population, with no sharp boundary between users who leave promptly and users who stay connected long after charging ends.

\begin{figure}[!htbp]
    \centering
    \includegraphics[width=0.85\textwidth]{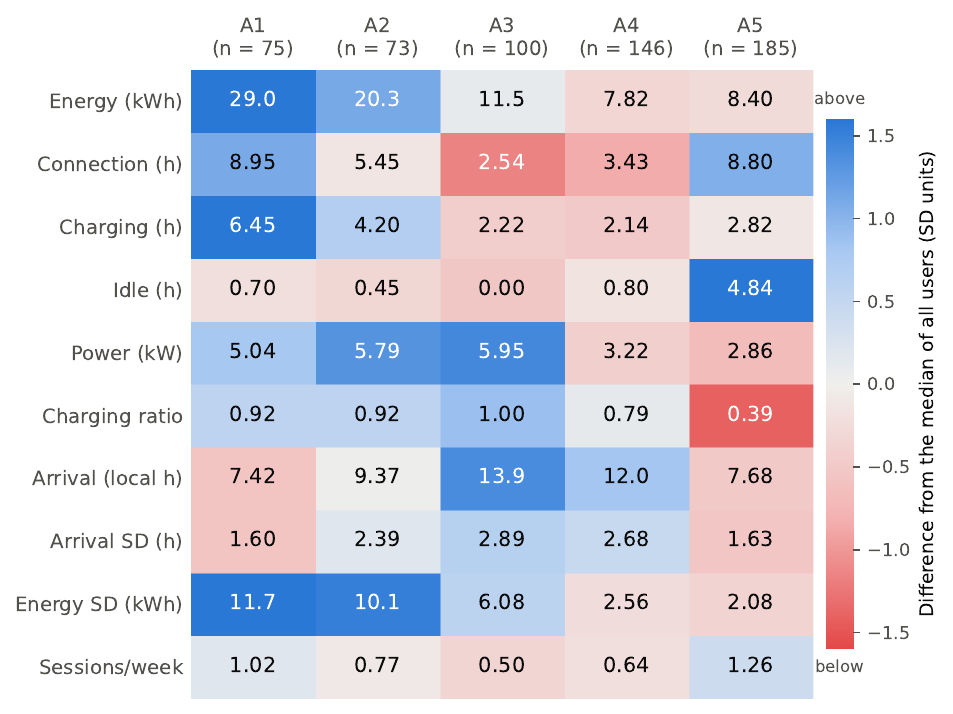}
    \caption{Archetype profiles. Cells show the median of each descriptor among the users of each archetype; colors show the difference from the median of all users in standard-deviation units. Blue cells are above and red cells below the median of all users, and near-white cells are close to it; for example, long-dwell idlers (A5) are far above the median on idle time and far below it on charging ratio. Sessions per week was not used to build the archetypes.}
    \label{M-fig:archetype_profiles}
\end{figure}

The internal indices and stability favored three archetypes (Supplementary Table~\ref{S-tab:k_selection}). The choice of five archetypes is therefore driven by interpretation, not by the internal indices or stability, which favor three. We report five archetypes as the main solution, as an interpretable resolution of the data rather than five natural types, and the three-archetype level as its coarse, statistically preferred view. Because the clustering is hierarchical, the five archetypes split the three broader groups without crossing them: a high-energy group (A1 and A2), a short-stay group (A3 and A4) and a long-dwell group (A5). The five-archetype solution remained moderately stable (median ARI 0.63, interquartile range 0.56--0.68), which is comparable to K-means with the same number of clusters (0.59, computed on the same users covered in both runs; scored on all users, with uncovered users assigned to the nearest centroid, Mapper reached 0.60), and it separates operationally distinct behaviors that the three-group level merges. The trajectory analysis in Section~\ref{M-sec:trajectory_results} gives direct evidence for this finer level: the two short-stay archetypes differ sharply in how often their users later become long-dwell idlers. Table~\ref{M-tab:archetype_summary} and Fig.~\ref{M-fig:archetype_profiles} summarize the five archetypes. Each archetype forms a connected region of the Mapper graph (Fig.~\ref{M-fig:mapper_graph}a).

\textbf{A1, high-energy early commuters} ($n=75$), arrive early (median 07:25), stay connected for about 9~h and draw the most energy per session (29.0~kWh), with a high charging ratio (0.92). They make up 13\% of users but receive 31\% of all delivered energy. Most A1 users (84\%) charge at JPL.

\textbf{A2, mid-morning high-energy chargers} ($n=73$), arrive around 09:22 and draw 20.3~kWh in a 5.5~h stay. Their charging is almost continuous (ratio 0.92), but the energy they request varies widely from session to session.

\textbf{A3, afternoon top-up users} ($n=100$), arrive in the early afternoon (median 13:56), stay for 2.5~h, charge at the highest power (5.95~kW) and  usually leave  when charging ends (median idle time 0~h; 54\% of their sessions had no idle time, but the 24\% of sessions idle for more than 1~h held 89\% of A3's idle time, which is why 25\% of A3's connected time was idle). They are the least frequent users (0.50 sessions per week).

\textbf{A4, midday short-stay users} ($n=146$), arrive around noon and stay for 3.4~h. They draw little energy (7.8~kWh) at low power (3.2~kW) and remain connected for about 0.8~h after charging ends.

\textbf{A5, long-dwell idlers} ($n=185$), form the largest archetype. They arrive early (07:41), remain connected for 8.8~h but charge for only 2.8~h, so their median idle time is 4.8~h and their charging ratio 0.39. They are also the most regular and most frequent users (1.26 sessions per week).

\begin{table}[t]
\centering
\small
\caption{Characteristics of the five behavioral archetypes. Descriptor rows give medians across the user profiles assigned to each archetype; operational rows are computed from all sessions of those users.}
\vspace{12pt}
\label{M-tab:archetype_summary}
\begin{adjustbox}{max width=\textwidth}
\begin{tabular}{lccccc}
\hline
 & \textbf{A1} & \textbf{A2} & \textbf{A3} & \textbf{A4} & \textbf{A5} \\
 & \parbox[t]{1.7cm}{\centering\scriptsize High-energy early commuters} & \parbox[t]{1.7cm}{\centering\scriptsize Mid-morning high-energy chargers} & \parbox[t]{1.7cm}{\centering\scriptsize Afternoon top-up users} & \parbox[t]{1.7cm}{\centering\scriptsize Midday short-stay users} & \parbox[t]{1.7cm}{\centering\scriptsize Long-dwell idlers} \\
\hline
Profiles ($n$) & 75 & 73 & 100 & 146 & 185 \\
Mapper nodes & 20 & 18 & 16 & 20 & 25 \\
JPL profiles (\%) & 84 & 59 & 50 & 53 & 67 \\
\hline
Charging energy (kWh) & 29.0 & 20.3 & 11.5 & 7.8 & 8.4 \\
Connection duration (h) & 8.95 & 5.45 & 2.54 & 3.43 & 8.80 \\
Charging duration (h) & 6.45 & 4.20 & 2.22 & 2.14 & 2.82 \\
Idle duration (h) & 0.70 & 0.45 & 0.00 & 0.80 & 4.84 \\
Charging power (kW) & 5.04 & 5.79 & 5.95 & 3.22 & 2.86 \\
Charging ratio & 0.92 & 0.92 & 1.00 & 0.79 & 0.39 \\
Arrival hour (local) & 7.4 & 9.4 & 13.9 & 12.0 & 7.7 \\
Arrival-hour variability (h) & 1.60 & 2.39 & 2.89 & 2.68 & 1.63 \\
Charging-energy variability (kWh) & 11.7 & 10.1 & 6.1 & 2.6 & 2.1 \\
Sessions per week$^{a}$ & 1.02 & 0.77 & 0.50 & 0.64 & 1.26 \\
\hline
Share of users (\%) & 13.0 & 12.6 & 17.3 & 25.2 & 32.0 \\
Share of connected port-hours (\%) & 17.5 & 10.3 & 5.3 & 14.7 & 52.3 \\
Share of idle port-hours (\%) & 8.2 & 7.2 & 3.0 & 12.5 & 69.1 \\
Share of delivered energy (\%) & 31.0 & 16.4 & 10.2 & 14.2 & 28.2 \\
Idle share of own connected time (\%) & 21.0 & 31.3 & 25.1 & 38.1 & 59.2 \\
\hline
\multicolumn{6}{l}{\footnotesize $^{a}$ Not used to build the archetypes.}
\end{tabular}
\end{adjustbox}
\end{table}

These differences have direct consequences for infrastructure use. Across all sessions of the 579 covered users, 44.8\% of connected port-hours were idle (45.1\% for all 656 profiled users and 44.8\% for all cleaned sessions; Section~\ref{M-sec:methods}). Long-dwell idlers (A5) are 32.0\% of users but account for 52.3\% of connected port-hours and 69.1\% of all idle port-hours, and 59.2\% of their own connected time is idle.  Because A5 is defined partly by median idle time, this share is partly built in. Without archetypes, idle time was concentrated to a similar degree: the Gini coefficient of idle port-hours per user was 0.69 (0.68 for all 656 profiled users), the 10\% of users with the most idle time held 51\% of it, and the 185 users with the most idle time, as many as A5, held 85\% (Supplementary Fig.~\ref{S-fig:lorenz}). A5 is therefore not the most concentrated group of its size; it is the users whose typical session is long and mostly idle. By contrast, the two high-energy archetypes (A1 and A2) together receive 47.4\% of delivered energy while accounting for 15.4\% of idle port-hours. Archetype membership was moderately associated with campus ($\chi^2 = 28.3$, $p = 1.1\times10^{-5}$, Cram\'er's $V = 0.22$). Apart from A1, which is concentrated at JPL, every archetype includes a substantial share of users from both campuses (50--67\% JPL, against 60\% JPL overall).

 \textit{Behavior or scheduling?} The inputs that drivers entered in the ACN application are consistent with a mainly behavioral origin of this idle time rather than a scheduling artifact, although they do not fully separate driver constraints, vehicle characteristics and charging-control effects (Supplementary Table~\ref{S-tab:driver_inputs}). Long-dwell idlers stated a median stay of 6.3~h but stayed 8.7~h, and 53\% of their sessions ended more than 1~h after the stated departure, against 15\% for afternoon top-ups. Of A5's idle time, 57\% fell before the stated departure, within the stay the driver had announced, and 43\% after it; A5 held a similar share of all idle time before and after the stated departure (69\% and 70\%). Only 8\% of A5 sessions received at least 95\% of the requested energy, so charging rarely ended because the request had been met; in most sessions it ended when the vehicle stopped drawing current, below a request that often exceeded what the battery could accept. Scheduling, where it lowers a vehicle's rate, lengthens charging and shortens idle time, so it is unlikely to explain the idle time observed. Vehicles do matter: 83\% of A5 sessions and 71\% of A4 sessions drew 3.6~kW or less on average, consistent with small onboard chargers, against 13\% for A3. Long-dwell idling therefore combines a long working-day stay with vehicles that need only a few hours to charge.

\subsection{Robustness and Comparison with Other Methods}
\label{M-sec:robust_results}

The archetypes were moderately stable (Supplementary Section~\ref{S-supp:results}). Across 50 random subsamples of 80\% of the profiles, the five-archetype labels agreed with the full-data labels with a median ARI of 0.63, and the held-out users matched their full-data labels with a median ARI of 0.64 (interquartile range 0.57--0.68). The split between afternoon top-ups (A3) and midday short stays (A4), on which the midday transition finding rests, was recovered in 78\% of the subsamples (39 of 50; Supplementary Section~\ref{S-supp:split}); in the median subsample, 68\% of A4 users stayed together and 25\% joined the group holding most A3 users. Across the eleven other Mapper settings near the selected one (10 to 20 intervals, 40\% or 50\% overlap, $\varepsilon$ of 1.1 or 1.3), the split was recovered in seven (Supplementary Table~\ref{S-tab:split_configs}), and it also appeared without any clustering (Section~\ref{M-sec:trajectory_results}). In the neighborhood of the selected Mapper configuration, the labels agreed with the selected solution with a median ARI of 0.59 (minimum 0.45). Archetypes derived from sessions before March 2020 agreed with the main analysis with an ARI of 0.55, and raising the minimum number of sessions per profile to 10 and 20 gave an ARI of 0.73 and 0.78. Persistent homology found no persistent loops beyond two null models, but some regions were more separated than expected. The 77 profiles outside the graph (11.7\%) were mainly irregular users, and the 164 users (28.3\%) whose memberships span archetypes concentrated in the A3--A4, A4--A5 and A2--A3 overlaps,  which include the A4--A5 boundary that the midday pathway crosses. Not every common move crossed a large overlap: the largest off-diagonal move, from A2 to A1 (24\%; Fig.~\ref{M-fig:trajectories}b), crossed the boundary shared by the fewest users (12).

K-means and Ward clustering of the covered users agreed moderately with the Mapper archetypes (ARI 0.62 and 0.47; Supplementary Table~\ref{S-tab:clustering_comparison}), and DBSCAN with the parameters used inside Mapper found only two clusters. The main difference lies in the short-stay region. K-means recovered A1 and A5 almost intact, but it split A3 and A4 by energy level rather than by time of day: it grouped part of A3 with A2 and part of A4 with A3. The Mapper archetypes instead separate afternoon top-up users, who leave immediately, from midday short-stay users, who idle. These two groups call for different operational responses.

\textit{Gaussian mixture.} A Gaussian mixture gives every user a membership probability, so it is the natural test of whether the Mapper results need a topological method (Table~\ref{M-tab:gmm}). With five components, its partition agreed only moderately with the archetypes (ARI 0.46) and was about as stable (median ARI 0.65 versus 0.63). The two methods differed most in what they mark as uncertain. GMM posteriors were close to 0 or 1: only 11.1\% of covered users had a largest posterior below 0.9, against 28.3\% with Mapper confidence below 1. Because the two thresholds are not on the same scale, the like-for-like comparison is by rank: when the same number of most uncertain users was taken from each method, 60 of 164 were flagged by both, against 46 expected by chance. The 77 irregular users that Mapper leaves outside the graph received confident mixture labels (92\% with posterior of at least 0.9). In both methods, the pairs of groups that share users anticipated the pairs between which users later moved (Spearman 0.82 for Mapper and 0.68 for the mixture), an exploratory difference. The midday pathway was also visible in mixture labels, and mixture uncertainty predicted neither shared endpoint. The two methods therefore represent membership uncertainty differently.  The difference, however, does not need the graph. The entropy of the archetype labels among a user's ten nearest neighbors, computed without the graph, shared 93 of its 164 most uncertain users with Mapper (chance 46), whereas Mapper and the mixture shared 60 (Table~\ref{M-tab:gmm}), and on every independent evaluation measure its AUC was within 0.04 of Mapper's, with no paired difference significant (Supplementary Table~\ref{S-tab:boundary_check}). On these measures, Mapper uncertainty tracked how imprecisely a user's profile is known slightly better than mixture uncertainty (AUC for the top quarter 0.55 against 0.49; difference 0.07, 95\% interval 0.003 to 0.13), whereas mixture uncertainty tracked the within-user variability of idle time (0.56 against 0.48; difference $-0.08$, $-0.14$ to $-0.02$) and of connection time (0.59 against 0.53) better, and the two did not differ for quarter-to-quarter change (0.57 for both). All of these associations were weak: on three of the four measures Mapper's AUC lay within the range of a random score (for profile imprecision, 0.45 to 0.56), and on the fourth only just above it. Mapper uncertainty thus reflects where a profile lies relative to the labels of its neighbors, and mixture uncertainty reflects session-to-session variability; neither is an effective measure of ambiguity.

\textit{An example.} A Caltech user with 181 sessions (median arrival 10:31, connection 5.1~h, idle 1.3~h) belongs to four Mapper nodes, three in A4 and one in A5 (outlined in Fig.~\ref{M-fig:mapper_graph}a), and is labeled A4 with confidence 0.75. The Gaussian mixture assigned the same user to its A4 component with posterior 0.95 and put the remaining probability on A2, not on the long-dwell component (posterior below 0.001). The graph therefore shows this user as bordering long-dwell idling, which the mixture does not. The user was placed in A4 in the first three quarters observed and in A5 in the third quarter of 2019. A single case illustrates what the graph displays; it is not evidence that the graph predicts such moves, and across all midday short-stay users simpler signals anticipated them as well as the graph did (Section~\ref{M-sec:trajectory_results}).

\begin{table}[t]
\centering
\small
\caption{Mapper archetypes compared with a five-component Gaussian mixture model (GMM, full covariance) fitted to the same standardized descriptors. GMM components were matched to archetypes by maximum overlap. Uncertainty is $1 -$ confidence for Mapper and $1 -$ the largest posterior probability for the GMM. $^{a}$For the GMM, a component counts when its posterior is at least 0.05; observed moves are pre-shutdown quarter-to-quarter transitions, each method in its own labels. Prospective rows use models fitted to sessions before July 2019 (419 transitions); intervals: user-level bootstrap 95\%.}
\vspace{12pt}
\label{M-tab:gmm}
\begin{adjustbox}{max width=\textwidth}
\begin{tabular}{lcc}
\hline
Property & Mapper & GMM \\
\hline
Agreement of five-group partitions (ARI) & \multicolumn{2}{c}{0.46} \\
Stability, 80\% subsamples (median ARI, IQR) & 0.63 (0.56--0.68) & 0.65 (0.60--0.70) \\
Covered users with uncertain membership (\%) & 28.3 (confidence $<$ 1) & 11.1 (posterior $<$ 0.9) \\
Users flagged by both (164 most uncertain from each) & \multicolumn{2}{c}{60 (chance 46); AUC 0.57} \\
 Shared with kNN label entropy, no graph (164 most uncertain; chance 46) &  93 &  55 \\
Irregular users outside the graph (77) & not assigned & 92\% with posterior $\geq$ 0.9 \\
Group pairs sharing users$^{a}$ & 6 of 10 & 8 of 10 \\
Shared-user pairs vs observed moves (Spearman) & 0.82 & 0.68 \\
Midday vs afternoon short stays into long-dwell & 34/214 vs 0/133 & 12/160 vs 2/150 ($p$ = 0.012) \\
Prospective AUC, idle time up by $\geq$1 h & 0.52 (0.45--0.58) & 0.47 (0.40--0.55) \\
Prospective AUC, large profile change & 0.54 (0.48--0.61) & 0.52 (0.44--0.58) \\
\hline
\end{tabular}
\end{adjustbox}
\end{table}

\subsection{Archetype Trajectories over Time}
\label{M-sec:trajectory_results}

\begin{figure}[!htbp]
    \centering
    \includegraphics[width=\textwidth]{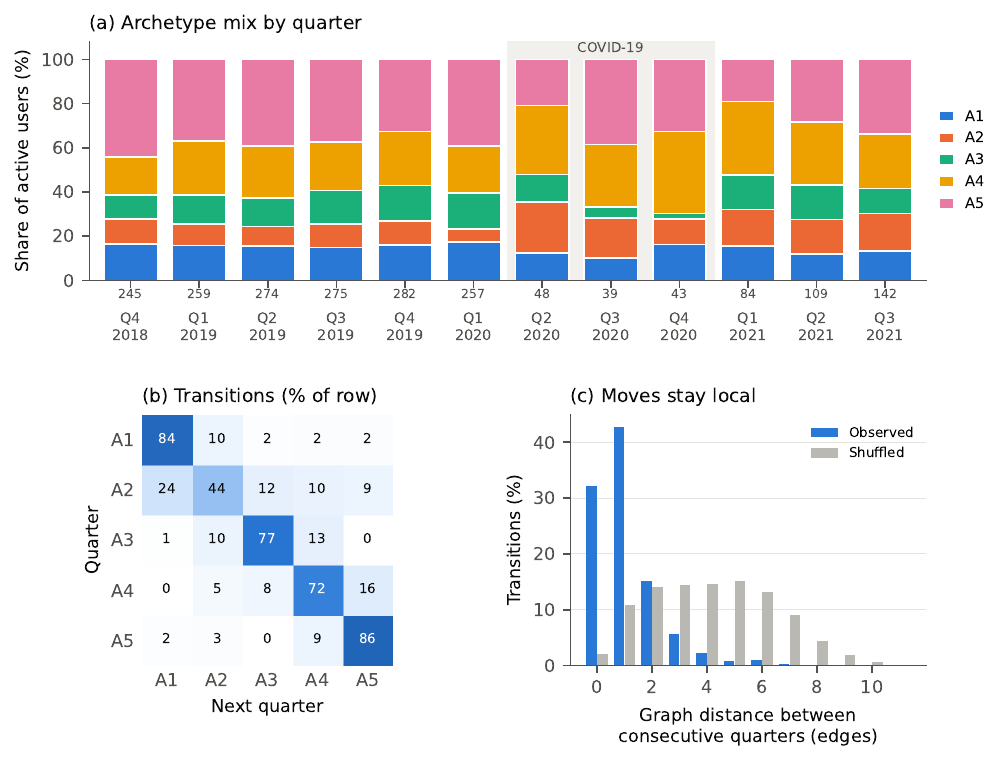}
    \caption{Archetype trajectories over time. (a) Archetype shares among users with at least five sessions in each quarter; numbers below the bars are the number of users, and the shaded band marks the COVID-19 shutdown. (b) Quarter-to-quarter transition percentages before the shutdown (1{,}038 transitions from 344 users); rows are the archetype in the first quarter. (c) Shortest-path distance on the Mapper graph between a user's positions in consecutive quarters, observed and with destinations shuffled among users.}
    \label{M-fig:trajectories}
\end{figure}

Before the shutdown, 344 users contributed 1{,}038 quarter-to-quarter transitions (Fig.~\ref{M-fig:trajectories}). In 77.4\% of them the user stayed in the same archetype, against 25.5\% expected by chance, and long-dwell idlers (86\%) were the most persistent. The most common move out of the short-stay group was from midday short stays (A4) to long-dwell idling (16\%), across the A4--A5 boundary identified by shared node memberships, whereas afternoon top-up users (A3) never made this move (0 of 133 transitions from 65 users, against 34 of 214 transitions from 107 A4 users; Fisher's exact $p = 2.9 \times 10^{-8}$; permutation test keeping each user's transitions together $p = 0.0002$). The 34 moves were made by 32 distinct users, 30 of whom moved once, so the contrast does not rest on a few repeated movers; of the 20 movers observed in the following quarter, 15 were still long-dwell idlers, which argues against pure estimation noise. This is a group-level association, not an individual forecast: 84\% of transitions from A4 did not lead to long-dwell idling. The contrast does not depend on the archetypes. Among short-stay quarterly profiles defined directly from the descriptors (median connection below 6~h), those arriving before 12:30 moved into A5 in 41 of 196 transitions, against 11 of 209 for later arrivals (user-level permutation $p = 0.0002$), and into a long-dwell profile defined without any clustering in 22 of 196 against 10 of 209 ($p = 0.016$); the result held with cut-offs at 12:00 and 13:00 ($p = 0.007$ and $0.013$).  This split includes mid-morning users similar to A2, so the robust statement is about short stays that begin earlier in the day rather than about midday stays specifically. The long-dwell group is almost the same at the three- and five-group levels (184 of 188 users), so the finer level adds information without changing the target of the idle-limit analysis. At the three-group level, 9.8\% of short-stay transitions (34 of 347) moved into the long-dwell group; this rate hides that all 34 came from midday short stays, which is the information the five-group level adds.

 \textit{Distance to long-dwell behavior.} Part of the contrast reflects geometry. A3 users arrive about six hours later than A5 users, whereas A4 borders A5: the quarterly profiles of A3 lay farther from the A5 centroid (median standardized distance 4.6) than those of A4 (3.3), and within A4 the move became rarer with distance (19 of 72, 8 of 71 and 7 of 71 transitions from the nearest to the farthest third). The distance ranges overlapped, however. Matched one to one on distance (65 pairs; median distance 4.1 for A4 and 4.3 for A3), A4 transitions still moved into A5 in 6 of 65 cases against 0 of 65 for A3 (Fisher's exact $p = 0.028$; user-level permutation $p = 0.010$). Matching on distance therefore shrinks the difference in rates from 16\% against 0\% to 9\% against 0\%: distance explains part of the contrast, and a smaller difference remains among users equally far from long-dwell behavior.

Changes of behavior were local on the Mapper graph: a user's home node moved by 1.1 edges on average between quarters, against 4.2 when destinations were shuffled ($p = 0.001$). This locality was not specific to the graph (Supplementary Table~\ref{S-tab:locality}): ranked against all destinations of the same quarter pair, the true destination had a mean percentile of 0.12 on the Mapper graph, 0.05 in the nine-descriptor space, 0.07 in the PCA lens and 0.09 on a ten-nearest-neighbor graph. Gradual change is therefore a property of the data. Users whose memberships spanned more than one archetype changed archetype more often (38.1\% against 17.4\% of their transitions; Mann--Whitney $p = 2.1\times10^{-5}$, rank-biserial $r = 0.29$).

\textit{Prospective test.} On the historical graph built from 412 profiles before July 2019, users stayed in their archetype in 78.0\% of 419 later transitions, and placement confidence anticipated label switching, that is, a change of archetype label (AUC 0.79, 95\% interval 0.74--0.84). The feeder pattern replicated: 19 of 100 transitions from a midday short-stay group moved to the historical long-dwell archetype, against 0 of 26 from an afternoon group (Fisher's exact $p = 0.012$) and 1 of 76 from all other short-stay groups ($p = 0.00016$).

\textit{Early warning.} Within the midday group, the graph did signal who would move (Table~\ref{M-tab:early_warning}). On the full-period graph, 21 of 92 transitions from A4 profiles with any A5 votes moved to A5 in the next quarter, against 13 of 122 without (user-level $p = 0.023$; these are the 214 transitions of Fig.~\ref{M-fig:trajectories}), and on the historical graph 13 of 41 against 6 of 59 (user-level $p = 0.006$). The A5 vote share predicted the move with an AUC of 0.66 retrospectively and 0.70 prospectively. Simpler signals did as well: the share of A5 labels among the same neighbors, the mixture posterior and the distance to the A5 centroid reached AUCs of 0.64 to 0.72, and no paired difference from the Mapper signal was significant. The early warning is therefore real and usable, but it reflects proximity to long-dwell behavior in the descriptor space rather than information that only the graph contains.

\begin{table}[t]
\centering
\small
\caption{Early warning of observed transitions from midday short stays into long-dwell idling. Transitions from A4 (or its historical analogue) to the next quarter; the outcome is a move to A5. AUC of each signal measured in the earlier quarter, with user-level bootstrap 95\% intervals, and the paired difference from the Mapper A5 vote share. Retrospective: full-period graph, pre-shutdown quarters. Prospective: graph built from sessions before July 2019, test quarters 2019Q3--2020Q1. The row ``Moved'' tests users with and without A5 votes with a logistic model estimated by generalized estimating equations, users as clusters (user-level $p$).}
\vspace{12pt}
\label{M-tab:early_warning}
\begin{adjustbox}{max width=\textwidth}
\begin{tabular}{lcccc}
\hline
 & \multicolumn{2}{c}{Retrospective (34 of 214 moved)} & \multicolumn{2}{c}{Prospective (19 of 100 moved)} \\
Signal & AUC & Mapper $-$ signal & AUC & Mapper $-$ signal \\
\hline
Mapper A5 vote share & 0.66 (0.55--0.76) & -- & 0.70 (0.56--0.83) & -- \\
Mapper graph distance to A5 & 0.67 (0.57--0.76) & $-$0.01 ($-$0.07 to 0.05) & 0.68 (0.56--0.79) & 0.02 ($-$0.06 to 0.10) \\
Neighbor A5 label share (no graph) & 0.64 (0.54--0.74) & 0.02 ($-$0.03 to 0.07) & 0.71 (0.59--0.83) & $-$0.02 ($-$0.05 to 0.03) \\
GMM long-dwell posterior & 0.69 (0.58--0.78) & $-$0.03 ($-$0.12 to 0.07) & 0.67 (0.54--0.80) & 0.02 ($-$0.08 to 0.13) \\
Distance to A5 centroid & 0.66 (0.55--0.76) & 0.00 ($-$0.06 to 0.07) & 0.72 (0.58--0.84) & $-$0.02 ($-$0.11 to 0.06) \\
Current median idle time & 0.65 (0.55--0.75) & 0.01 ($-$0.08 to 0.09) & 0.62 (0.46--0.75) & 0.08 ($-$0.03 to 0.20) \\
\hline
Moved, users with any A5 vote & \multicolumn{2}{c}{21/92 vs 13/122 (user-level $p$ = 0.023)} & \multicolumn{2}{c}{13/41 vs 6/59 (user-level $p$ = 0.006)} \\
\hline
\end{tabular}
\end{adjustbox}
\end{table}

 The K-means baseline performed comparably on its own endpoint (AUC 0.79). On endpoints shared by both methods, Mapper confidence did not predict a rise in idle time (AUC 0.52), and all scores were weak for large changes of the descriptor profile (Supplementary Table~\ref{S-tab:prospective}). Low confidence therefore marks users whose archetype label is unstable because they sit near a boundary, not users whose behavior is about to change.

\textit{COVID-19 shutdown.}  Users who returned after the shutdown changed archetype more often than under normal drift (54.5\% kept their archetype, against 71.3\% between two windows twelve months apart; Fisher's exact $p = 0.005$), while long-dwell idlers mostly remained long-dwell idlers (Supplementary Section~\ref{S-supp:covid}).  All ten confirmatory tests remained significant at the 5\% level after Holm correction (largest adjusted $p = 0.040$; Supplementary Table~\ref{S-tab:holm}).

\subsection{Idle-Limit What-If Analysis}
\label{M-sec:policy_results}

\begin{figure}[!htbp]
    \centering
    \includegraphics[width=\textwidth]{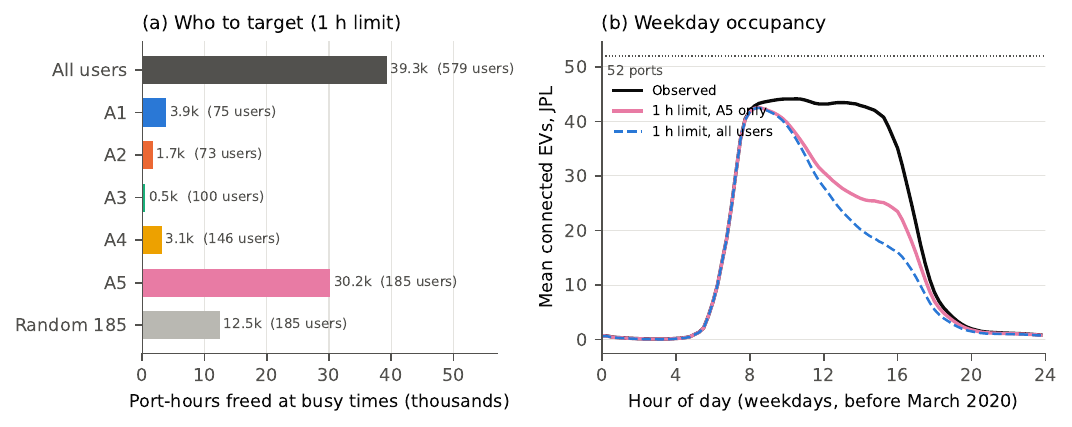}
    \caption{Idle-limit what-if with a 1~h grace period. (a) Port-hours freed in busy intervals (at least 80\% of ports occupied) by target group; ``Random 185'' is the mean over 200 random sets of 185 covered users. (b) Mean weekday occupancy at JPL before March 2020, observed and with the idle limit applied to long-dwell idlers only or to all covered users.}
    \label{M-fig:policy}
\end{figure}

Busy intervals were common at JPL and rare at Caltech. Mean occupancy reached at least 80\% of JPL's ports in 10.1\% of all 15-minute intervals (2{,}594~h), against 0.9\% (261~h) at Caltech. All busy intervals fell on weekdays, with a median time around midday. Table~\ref{M-tab:policy} and Fig.~\ref{M-fig:policy} summarize the idle-limit scenarios. With a 1~h grace period applied to all covered users, 91{,}500 port-hours would have been freed over the study period, 39{,}300 of them in busy intervals. Applying the same limit only to the 185 long-dwell idlers (32\% of users) freed 66{,}500 port-hours, including 30{,}200 in busy intervals. This is 77\% of the potential busy-time relief of the universal policy.  Because A5 is selected partly on idle time, this in-sample figure is a reference rather than a test: ranking the same number of users by median idle time recovered 76\%, and ranking them by idle port-hours, which uses the outcome itself, recovered 91\% (Table~\ref{M-tab:policy}). The fair comparison is the out-of-sample one below. Over all hours rather than busy intervals only, the same limit freed 72.6\% of the port-hours freed by the universal limit (random sets 32.3\%); this all-hours measure is the one compared with Palo Alto, where busy intervals could not be defined. Random sets of 185 users achieved 32\% on average (5th to 95th percentile 24\% to 40\%; maximum over 200 sets 47\%), so the gain comes from targeting rather than from the number of users reached. Per targeted user, the A5 policy freed 163 busy port-hours, against 68 for the universal policy. The result was similar for grace periods of 0.5~h and 2~h (75\% and 80\% of the universal benefit). No other archetype accounted for more than 11\% of it. If compliance falls with idle time, the universal limit loses relief too, so the targeted share declines only gradually: with compliance falling from 100\% to 75\%, 50\% or 25\% between the least and the most idle user, the long-dwell limit recovered 75\%, 72\% and 65\% of the universal relief (random sets 31\% under the 50\% gradient; Supplementary Table~\ref{S-tab:compliance}).

The effect is concentrated in the afternoon (Fig.~\ref{M-fig:policy}b). At JPL, with the A5 limit, mean weekday occupancy at 14:00 fell from 42.9 to 25.9 vehicles, close to the 20.2 under the universal limit, whereas the morning peak changed little because idling begins only after charging ends. Whether the freed capacity would be used depends on afternoon demand that the data do not record.  The busy intervals also include the idle vehicles that the limit removes, so many of them would no longer be busy. Recomputed after the limit, busy time at JPL fell from 2{,}594~h to 973~h under the universal limit and to 1{,}038~h under the A5 limit; the A5 limit thus removed 96\% of the busy time that the universal limit removed. Counting freed time only in intervals that would still be busy gives, over both sites, about 2{,}900 busy port-hours for the universal limit and 3{,}200 for the A5 limit, which leaves more intervals busy (Supplementary Section~\ref{S-supp:lower_bound}). Restricting freed port-hours to intervals that remain busy after the simulated policy provides a residual-occupancy sensitivity scenario. It does not establish a positive lower bound on additional charging demand served. The targeting comparison is similar in this scenario: counted in the intervals that remain busy under the universal limit, the A5 limit freed 90\% of what the universal limit freed, against 77\% in Table~\ref{M-tab:policy}.

\begin{table}[t]
\centering
\small
\caption{Idle-limit what-if. Each session's idle time is cut to the grace period; port-hours are summed over all sessions of the targeted users (2018--2021). Busy times are 15-minute intervals in which the observed (baseline) mean occupancy was at least 80\% of a site's ports. Random: mean over 200 random sets of 185 covered users, with the 5th--95th percentile of the share in brackets. Values assume full compliance, scale linearly with the compliance rate, and are potential rather than realized capacity.  $^a$In-sample rankings of covered users with the same budget as A5; ranking by idle port-hours uses the outcome itself and is an upper reference, not a rule that could be applied in advance (the out-of-sample comparison is in Table~\ref{M-tab:targeting}).}
\vspace{12pt}
\label{M-tab:policy}
\begin{adjustbox}{max width=\textwidth}
\begin{tabular}{llrrrrr}
\hline
Grace & Target & Users & Freed port-h & At busy times & Share of all-user & Busy port-h \\
 & & & (thousands) & (thousands) & busy total (\%) & per user \\
\hline
0.5 h & All users & 579 & 104.4 & 45.3 & 100 & 78 \\
0.5 h & A5 only & 185 & 74.1 & 34.1 & 75 & 184 \\
0.5 h & Random & 185 & 33.2 & 14.4 & 32 (25--40) & 78 \\[2pt]
1 h & All users & 579 & 91.5 & 39.3 & 100 & 68 \\
1 h & A5 only & 185 & 66.5 & 30.2 & 77 & 163 \\
1 h & Random & 185 & 29.6 & 12.5 & 32 (24--40) & 68 \\
 1 h &  Top by median idle time$^a$ &  185 &  67.8 &  30.0 &  76 &  162 \\
 1 h &  Top by idle port-h$^a$ &  185 &  79.2 &  35.8 &  91 &  194 \\[2pt]
2 h & All users & 579 & 69.0 & 28.4 & 100 & 49 \\
2 h & A5 only & 185 & 52.1 & 22.8 & 80 & 123 \\
2 h & Random & 185 & 22.3 & 9.1 & 32 (24--41) & 49 \\
\hline
\end{tabular}
\end{adjustbox}
\end{table}

\textit{Out-of-sample targeting comparison.} Selected from data before July 2019 and evaluated from July 2019 to February 2020, the historical Mapper long-dwell archetype (138 users) captured 61.7\% of the potential busy-time relief of a universal limit (Table~\ref{M-tab:targeting}). Ranking users by historical idle port-hours captured 62.6\%, and a K-means idle-risk score 61.6\%, neither significantly different from Mapper; rules that take a single K-means cluster did worse (58.8\%), and random users captured 26.7\%. Caltech never reached the busy threshold in this period, so this comparison rests on one congested site, JPL, and should be read as a single-site result. Targeting therefore matters, but the Mapper archetype does not select users better than a direct ranking by past idle time. The idle-limit results did not depend on the busy threshold or the Caltech port count (Supplementary Table~\ref{S-tab:threshold}).

\begin{table}[t]
\centering
\small
\caption{Out-of-sample targeting of a 1~h idle limit. Users were selected from sessions before July 2019 (budget 138 users, the size of the historical Mapper long-dwell archetype); potential busy-time relief was evaluated on sessions from July 2019 to February 2020 (17,957 busy port-hours freed if all users were targeted). Intervals: 95\% day-level bootstrap.}
\vspace{12pt}
\label{M-tab:targeting}
\begin{adjustbox}{max width=\textwidth}
\begin{tabular}{lrrcc}
\hline
Targeting rule & Users & Busy port-h & Share of universal (\%) & Difference from Mapper (pp) \\
\hline
Mapper long-dwell archetype & 138 & 11,079 & 61.7 (60.1--63.2) & -- \\
Top users by idle port-hours & 138 & 11,246 & 62.6 (60.8--64.5) & +0.9 ($-$0.2 to +2.0) \\
Top users by median idle time & 138 & 11,074 & 61.7 (60.1--63.2) & 0.0 ($-$0.8 to +0.8) \\
K-means idle-risk score$^{a}$ & 138 & 11,064 & 61.6 (59.9--63.2) & $-$0.1 ($-$0.6 to +0.5) \\
K-means, highest idle-burden cluster$^{b}$ & 138 & 10,567 & 58.8 (57.3--60.3) & $-$2.8 ($-$3.5 to $-$2.2) \\
Random users$^{c}$ & 138 & 4,803 & 26.7 (26.2--27.3) & $-$34.9 ($-$36.0 to $-$33.8) \\
\hline
\multicolumn{5}{l}{\footnotesize $^{a}$ Soft K-means membership times each cluster's mean historical idle port-hours; top users selected.} \\
\multicolumn{5}{l}{\footnotesize $^{b}$ Cluster with the largest total historical idle time, filled to the budget with the users closest to the centroids.} \\
\multicolumn{5}{l}{\footnotesize $^{c}$ Mean of 500 random sets; 5th--95th percentile of the share 19--35\%.} \\
\multicolumn{5}{l}{\footnotesize Not budget-matched: the K-means cluster with the highest median idle time had 14 users and 0.0\% of the benefit.}
\end{tabular}
\end{adjustbox}
\end{table}

\subsection{External Replication on Other Charging Data}
\label{M-sec:pa_results}

Public charging in Palo Alto differs strongly from the ACN workplaces (Table~\ref{M-tab:palo_alto}): 2{,}921 driver profiles at nine sites stayed connected for a median of 1.6~h rather than 6.0~h, and only 13.8\% of connected time was idle. With unchanged settings the structure was weaker. The data supported three groups rather than five (short top-ups, medium charges and a small long-dwell group), the five-group solution was less stable (median ARI 0.46 against 0.63), and short stays were not split by time of day, so the midday pathway could not be tested. Four findings replicated. Idle time was again concentrated in a small long-dwell group (4.4\% of users, 23.3\% of idle port-hours); a 1~h idle limit for this group freed 22.7\% of the port-hours freed by a universal limit over all hours (busy intervals could not be defined), against 4.4\% for random sets of the same size; the contrast with the Gaussian mixture held (29.5\% of Mapper users between archetypes, against 7.4\% with a posterior below 0.9; by rank, the two methods shared 247 of their 803 most uncertain users, against 237 by chance); and the archetypes were persistent (81.3\% of quarterly transitions). The early warning also held, on a small sample, prospectively on a graph built before July 2019 (9 of 83 against 5 of 432 moves; AUC 0.78), and again simpler signals did as well (current idle time 0.81). The ACN archetypes did not transfer as such: placed on the fixed ACN graph, 99\% of Palo Alto profiles were labeled as ACN short stays, and the Palo Alto long-dwell group mapped to midday short stays (A4). Long-dwell idling in public charging is a milder form of a behavior that at ACN is still a short stay. Full details are given in Supplementary Section~\ref{S-supp:extended}.

In South Korea, where idle time is not recorded and seven descriptors were used, 956 profiles gave a graph covering 89.1\% of them, with five or six supported groups separated mainly by charger type and session length (five-group stability 0.57). The contrast with the Gaussian mixture replicated a third time (35.3\% of Mapper users between archetypes, against 20.1\% with a posterior below 0.9;  116 of the 301 most uncertain users shared, against 106 by chance; 89\% of users outside the graph labeled confidently), and users kept their archetype in 73.9\% of quarterly transitions, against 24.5\% by chance.  Because charger type could dominate this structure, the analysis was repeated on slow chargers only, and both results held (Supplementary Section~\ref{S-supp:reselect}).

\textit{Re-selected settings.} The replications kept the ACN settings so that nothing was fitted to the new data. Applying the ACN selection rule to each dataset instead (Supplementary Section~\ref{S-supp:reselect}) gave a single connected graph in both. In Palo Alto (30 intervals, $\varepsilon = 1.1$) the three components seen with the ACN settings disappeared, and the uncertainty contrast became stronger (45.8\% against 7.2\%). In South Korea (20 intervals, $\varepsilon = 1.3$) the contrast shrank to 24.7\% against 20.2\%. The archetype labels agreed only moderately with those from the fixed settings (ARI 0.34 and 0.42). The share of users between archetypes therefore depends on the resolution of the graph, and the South Korean replication of the contrast is weak.

\begin{figure}[!htbp]
    \centering
    \includegraphics[width=\textwidth]{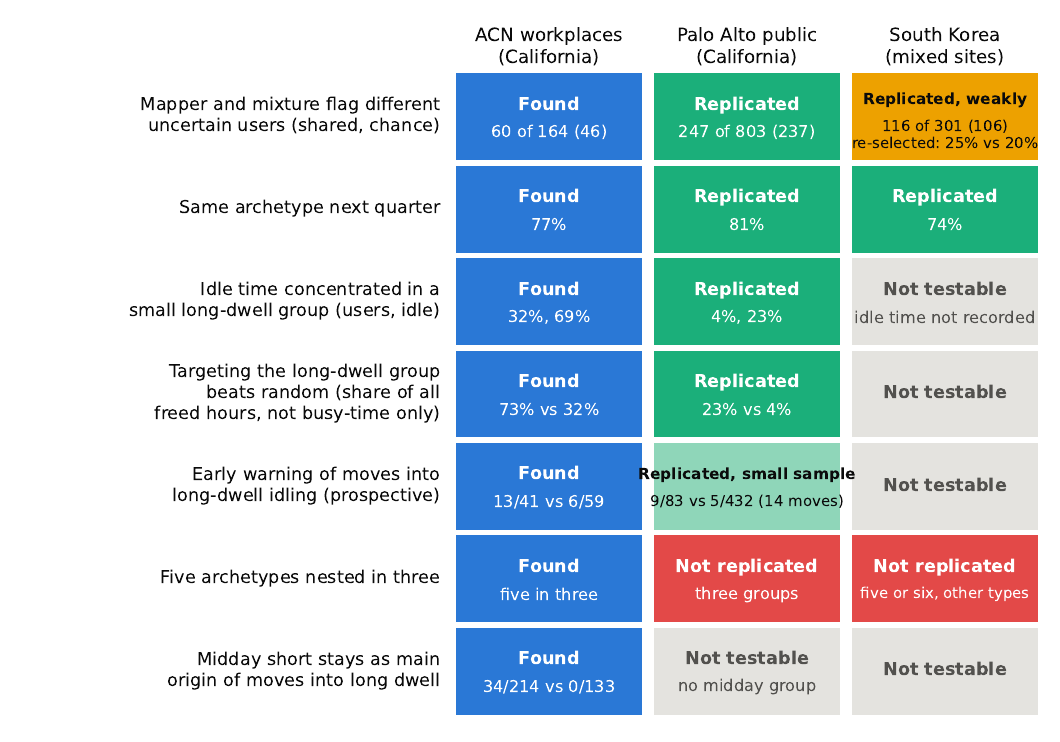}
    \caption{Which findings were replicated? Each cell shows whether a finding from the ACN workplaces replicated in public charging in Palo Alto and at a commercial operator in South Korea, with the key numbers. ``Not testable'' means that the data do not allow the test (South Korea does not record idle time; Palo Alto has no midday short-stay group).  The first row compares, by rank, the most uncertain users of Mapper and of the Gaussian mixture (as many from each as Mapper has users between archetypes), with the overlap expected by chance in brackets; an overlap near chance means that the two methods flag different users.} ``Replicated, weakly'': the contrast held with the ACN settings but nearly vanished in the shares of uncertain users (25\% vs 20\%) when the graph settings were re-selected for South Korea. ``Replicated, small sample'': the Palo Alto prospective test rests on 14 moves. Targeting is compared over all freed hours, because busy intervals could not be defined in Palo Alto; the busy-time figure for ACN is 77\%.
    \label{M-fig:replication}
\end{figure}

Figure~\ref{M-fig:replication} summarizes which findings replicated across the three datasets.

\begin{table}[p]
\centering
\footnotesize
\caption{External replication with unchanged Mapper and clustering settings: ACN, public charging in Palo Alto (2018--2020) and a commercial operator in South Korea (2021--2022), where idle time is not recorded. Early-warning populations differ between ACN and Palo Alto.}
\vspace{12pt}
\label{M-tab:palo_alto}
\begin{adjustbox}{max width=\textwidth, max totalheight=0.8\textheight}
\begin{tabular}{>{\raggedright\arraybackslash}p{4.2cm}>{\raggedright\arraybackslash}p{3.5cm}>{\raggedright\arraybackslash}p{3.7cm}>{\raggedright\arraybackslash}p{3.5cm}}
\hline
 & ACN (workplace) & Palo Alto (public) & South Korea (mixed sites) \\
\hline
Sites, user profiles & 2 campuses, 656 & 9 sites (59 ports), 2,921 & 14 site types (2,119 chargers), 956 \\
Descriptors & 9 & 9 & 7 (no idle time or charging ratio) \\
Median connection time per profile & 6.0 h & 1.6 h & 1.2 h \\
Idle share of connected time & 44.8\% & 13.8\% & Not recorded \\
Mapper graph (same settings) & 99 nodes, 312 edges, 1 component, 88.3\% covered & 42 nodes, 106 edges, 3 components, 93.2\% covered & 71 nodes, 217 edges, 2 components, 89.1\% covered \\
Supported number of groups & 5 nested in 3 & 3 (four or more add groups of at most 8 users) & 5 or 6 (seven or more add groups of 4 users) \\
Stability, five groups (median ARI) & 0.63 & 0.46 & 0.57 \\
Users between archetypes (Mapper) & 28.3\% & 29.5\% & 35.3\% \\
GMM posterior below 0.9 & 11.1\% & 7.4\% & 20.1\% \\
 Most uncertain users shared by Mapper and GMM (chance) &  60 of 164 (46) &  247 of 803 (237) &  116 of 301 (106) \\
Uncovered users labeled with GMM posterior $\geq$ 0.9 & 92\% & 95\% & 89\% \\
Long-dwell group: share of users, of idle hours & 32.0\%, 69.1\% & 4.4\%, 23.3\% & Not recorded \\
1~h idle limit on long-dwell group: share of all freed hours, not busy-time only (random set) & 72.6\% (32.3\%) & 22.7\% (4.4\%) & Not recorded \\
Same archetype next quarter (chance) & 77.4\% & 81.3\% & 73.9\% (24.5\%) \\
\multicolumn{4}{l}{\textit{Early warning: next-quarter moves into the long-dwell group, with vs without long-dwell votes}} \\
\quad Population tested & Midday short stays (A4) & All profiles outside the long-dwell group & Not testable: idle time not recorded \\
\quad Retrospective (full-period graph) & 21/92 vs 13/122 & 44/410 vs 16/1,700 & -- \\
\quad Prospective (graph from data before July 2019) & 13/41 vs 6/59 & 9/83 vs 5/432 & -- \\
\quad Prospective AUC: vote share; current idle time & 0.70; 0.62 & 0.78; 0.81 & -- \\
Midday pathway into long-dwell idling & Replicated prospectively & Not testable: short stays not split by time of day & Not testable \\
Placed on the ACN graph & -- & 94\% within the ACN behavior space; 99\% labeled A3 or A4; long-dwell group labeled A4 (117 of 120) & Not possible (different descriptors) \\
\hline
\end{tabular}
\end{adjustbox}
\end{table}

\FloatBarrier
\section{Discussion}
\label{M-sec:discussion}

\subsection{Interpretation of the Archetypes}

The five archetypes describe workplace charging along three broad patterns: how much energy a user needs, when the user arrives, and whether the vehicle is moved once charging ends. High-energy users (A1 and A2) need long charging sessions and use most of their connected time to charge. Short-stay users (A3 and A4) arrive later in the day and need little energy. Long-dwell idlers (A5) arrive early, need modest energy, and leave their vehicles connected for the rest of the working day. The split between A3 and A4 shows that short stays are not one behavior. Afternoon top-up users charge quickly and leave, whereas midday short-stay users charge slowly and wait after charging ends.  The low charging power of midday short stays and long-dwell idlers (median 3.2 and 2.9~kW) points to vehicles with small onboard chargers, which complete a modest charge in a few hours; the driver inputs suggest that the long connections that follow nevertheless reflect the length of the driver's stay, which often extends beyond the stated departure (Section~\ref{M-sec:results}).

Several archetypes resemble user types found in other settings. For example, \citet{helmus2020typology} also distinguished daytime office-hours users from visitors in public charging data from the Netherlands. The prominence of long-dwell idling is specific to workplace charging, where the parking duration is set by the working day rather than by the charging need. This is consistent with the long dwell times reported when the ACN dataset was introduced \citep{lee2019acndata}, and our Palo Alto replication supports it directly: in public charging, long-dwell idlers were 4.4\% of users, against 32\% at the ACN workplaces (Section~\ref{M-sec:pa_results}).

\subsection{What the Topological View Adds}

Mapper did not produce more compact or more stable groups than K-means, and it did not predict or select users better than simpler tools. The reason to use it here is the shape of the data. Charging behavior forms one connected, weakly separated structure (silhouette coefficients between 0.21 and 0.38 for every clustering method and number of groups tested), with skewed and bounded variables and irregular users at its edges. In such data any partition is partly arbitrary, and the useful questions are where the boundaries lie, who sits on them, and which behaviors border each other. Mapper answers these questions without assuming a shape for the groups. It showed a single connected behavioral space with a dense core and extended branches; constraining archetypes to connected regions of the graph separated short stays by time of day and idling, whereas K-means separated them by energy; and overlapping node memberships identified the 28.3\% of users between archetypes and the boundaries along which users later moved, including the A4--A5 boundary that the midday pathway crosses.  The uncertainty itself, however, was not specific to the graph. A Gaussian mixture represented uncertainty differently: its posteriors were nearly certain for most users; it gave confident labels to irregular users that Mapper leaves outside the graph, and its uncertain users were largely different. This contrast held in all three datasets, although in South Korea it was weak when the graph settings were reselected, so the share of users between archetypes depends partly on the resolution of the graph.  But the entropy of archetype labels among a user's nearest neighbors, which needs no graph, reproduced Mapper's ranking of uncertain users, and on the independent evaluation measures both stayed close to what a random score achieves. Mapper's uncertainty is therefore a local-neighborhood view that a nearest-neighbor computation also provides, not an effective measure of ambiguity. The graph also displays which groups touch, although this display was not tested against a control, nor was whether it improves operators' decisions.

The comparisons with simpler methods define the limits of this contribution (Table~\ref{M-tab:protocol}). Of the eight claims about Mapper in Table~\ref{M-tab:protocol} (the ninth row tests whether the findings transfer), two held up against their controls: that the structure is real  and that the groups are interpretable.  The claim about boundary users differed from the mixture but did not survive the nearest-neighbor control. The two claims that held should be read narrowly. They show that the data have a connected structure with an interpretable split of the groups and that Mapper can display this structure and map which groups are adjacent. They do not show that Mapper produces more useful information than the alternatives; the value of the map to operators was not tested. Locality of change, the midday transition pattern, early warning, the value of targeting and the ranking of boundary users were held as findings about charging behavior but were reproduced by simpler methods, and no method's uncertainty score anticipated behavioral change. The last row of the protocol tests the findings rather than the method: the uncertainty contrast replicated in Palo Alto and, weakly, in South Korea; idle concentration, the gain from targeting and the early warning replicated in Palo Alto, where idle time is recorded; and the archetypes and the midday pathway were specific to workplaces (Fig.~\ref{M-fig:replication}). We consider this audit, which can be repeated on other data with the code available from the corresponding author, a more durable contribution than any single comparison, because it tells future users of topological methods which claims to test before making them.

The robustness checks also separate two levels of the midday finding. The precise five-archetype partition is sensitive to parameter choice: the split between afternoon top-ups and midday short stays disappeared in four of eleven neighboring Mapper settings and in 22\% of subsamples. The broader association between arrival time and later long-dwell idling is more robust, because it held when short stays were split by arrival time without any clustering and with different cut-offs.  Matching transitions on their distance from long-dwell behavior showed that part of the A3--A4 contrast is geometric, because afternoon top-up users lie farther from A5; a smaller difference remained among users equally far away, so earlier arrival among short stays is associated with later long-dwell idling beyond proximity alone. We therefore regard the arrival-time association as the finding and the A3--A4 boundary as one useful way of drawing it.

\subsection{When Mapper Is Worth Using}

Our experiments suggest the kind of data for which this framework is recommended. It suits entity-level profiles aggregated from repeated events, such as charging sessions, trips or transactions, when the behavior is continuous and weakly separated, so that hard partitions are arbitrary and many entities lie between groups. It suits moderate numbers of interpretable descriptors whose main variation a low-dimensional lens can capture (here nine descriptors, with 68.8\% of the variance in two principal components), and skewed or bounded variables for which Gaussian assumptions are poor. It needs hundreds of entities or more, because Mapper clusters within slices of the lens: with 412 historical profiles, coverage fell from 88.3\% to 79.6\%. It needs enough events per entity, because profiles built from few events are noisy: restricting the analysis to users with at least 10 or 20 sessions reproduced the archetypes closely (ARI 0.73 and 0.78), and the irregular users outside the graph were mainly occasional chargers. Finally, it is most useful when the data are observed over time so that the graph can serve as a fixed map for later observations. The Palo Alto replication shows the other side of these conditions. Short public sessions with little idle time gave a weaker structure: three groups instead of five, lower stability, and no time-of-day split among short stays. The parts of the analysis that depend on the shape of the behavior space, such as the number of archetypes and the specific pathways, should therefore be re-derived for each setting, whereas the parts that depend on the concentration of idle time, such as the gain from targeting, are carried over.

Mapper is less useful when the goal is prediction or the selection of individuals, where a direct ranking or a simpler model performed as well; when groups are well separated, where K-means is simpler and as informative; for small samples; and when its parameters cannot be checked with stability and sensitivity analyses such as those reported here. We therefore recommend Mapper as an exploratory and interpretive layer used alongside a simple baseline, not as a replacement for it.

\subsection{Implications for Charging Operators}

Idle time is the dominant inefficiency at these sites, and it is concentrated:  the third of users with the most idle time hold 85\% of it. Selected from past data, either as the long-dwell archetype or by ranking past idle time, a third of users captured about 62\% of the busy-time relief of a universal limit at JPL, the only site that reached the busy threshold out of sample, against 27\% for random users; in sample, the long-dwell limit recovered 77\% and removed 96\% of the busy time that a universal limit removed. The same users can be found by ranking drivers by past idle time; the archetype adds who they are  (drivers who stay the working day with vehicles that charge slowly), that they are a stable group (86\% kept their archetype from one quarter to the next), and where new idlers come from. The worked example in Section~\ref{M-sec:robust_results} shows the kind of information involved: a midday short-stay user whose nodes reach into the long-dwell region, which a mixture posterior did not indicate, although label entropy among the user's nearest neighbors, without the graph, also marks this user as uncertain. Concentrating a policy on a third of users also reduces friction for everyone else; for commuters who cannot leave their desks, notifications with a short grace period or valet-style port swapping may be more acceptable than fees. The freed capacity appears in the afternoon, when short-stay users arrive, so the benefit depends on afternoon demand and on compliance.  Many busy intervals would stop being busy once idle vehicles leave: recomputed after the long-dwell limit, busy time at JPL fell by 60\%, so the limit relieves congestion directly as well as freeing ports. High-energy users (A1 and A2) receive almost half of the delivered energy, so smart-charging schedulers \citep{lee2021acn} should protect their energy delivery. Midday short-stay users deserve particular attention: those with any long-dwell votes in their placement moved into long-dwell idling about three times as often in the prospective test (32\% against 10\%), so a short watch list for early nudges can be drawn from past sessions, although a simple distance to the long-dwell group gives a similar list.

Two of these recommendations follow directly from the simulations and the out-of-sample comparison: limiting idle time for long-dwell idlers recovers most of the potential busy-time relief, also when heavy idlers comply less, and the same users can be selected by ranking past idle time. The others (notifications or valet service, protecting the energy of high-energy users, and a watch list of midday short-stay users) are proposals that the results motivate but do not test. The simulation also holds arrival and departure behavior fixed; drivers facing an idle limit might arrive later, move their vehicle and return, or stop using the chargers, and only the last of these frees ports without serving demand, so field trials are needed to measure the realized effect. To avoid penalizing employees who cannot leave their desks, a targeted policy can be framed as a rule that applies to everyone but binds only beyond the grace period, with valet swapping or longer grace periods on request.

\subsection{Limitations}

Several limitations should be noted. First, the operational findings were replicated only in Palo Alto, which is also in California; the South Korean data cover another country but do not record idle time, and residential and fleet charging were not tested. In Palo Alto, the long-dwell group is small; the prospective early-warning test rests on 14 moves, and freed port-hours could not be restricted to busy intervals. The replications used the ACN settings unchanged; with re-selected settings, the uncertainty contrast in South Korea was weak. Second, user identifiers exist only for sessions started through the ACN application (73\% of cleaned sessions) and are site-specific, and profiles with few sessions have uncertain variability descriptors; the archetypes therefore describe identifiable, regular users. Sessions without an identifier were mainly at the public Caltech garage and shorter, although their idle share was similar (43.9\% against 45.1\%). Third, the study period includes the COVID-19 pandemic; the structure was broadly preserved with pre-pandemic sessions only (ARI 0.55), but the later sessions are fewer. Fourth, Mapper used a linear PCA lens that explains 68.8\% of the variance, and 11.7\% of profiles, mainly irregular users, were not covered by the graph.  The data record neither vehicle models nor the scheduler's decisions: driver inputs are consistent with idle time being mainly behavioral, but a stated departure may be a default rather than a plan, and low charging power points to small onboard chargers without identifying them. Fifth, the what-if analysis assumes full or idle-dependent compliance and no other change in behavior, and busy intervals are defined from observed occupancy, so the results describe potential relief rather than a demonstrated reduction in congestion. Sixth, the prospective tests cover only the eight months after the cut-off, and only JPL reached the busy threshold in that period. Seventh, quarterly profiles rest on fewer sessions, so part of the measured switching reflects estimation noise, and quarterly aggregation smooths over short spells of different behavior within a quarter. The transitions are observed associations, not causal pathways: a change of work schedule, campus, vehicle, home-charging access or commute could move a user from a midday short stay to a long dwell, and none of these is recorded. Eighth, without ground truth on group membership, the comparison with a Gaussian mixture shows that the representations differ, not that either is more accurate, and a nearest-neighbor computation without the graph reproduced Mapper's ranking of uncertain users; and the interpretive benefits of the graph were not evaluated with operators. Finally, the five archetypes are an interpretable resolution of three statistically preferred groups, and their moderate stability (median ARI 0.63) means that labels near boundaries should be read with the confidence score; the A3--A4 split behind the midday transition finding was recovered in 78\% of subsamples and in seven of eleven neighboring Mapper settings, and the midday contrast also held without any clustering and, with a smaller difference, among transitions matched on their distance from long-dwell behavior.

\section{Conclusion}
\label{M-sec:conclusion}

This paper asked who idles at workplace chargers, how drivers move into idling, and which answers carry over to other settings, using a Mapper-based framework and a structured claim audit against simpler controls; the decision value of the graph's visual display was not evaluated. At the ACN workplaces, 44.8\% of connected port-hours were idle, and this idle time was concentrated among few users (Gini coefficient 0.69). Driver-entered departure times are consistent with a behavioral contribution to prolonged occupancy. However, the available records do not fully separate driver constraints, vehicle characteristics and charging-control effects. Selected from earlier data, a long-dwell archetype captured 62\% of the potential busy-time relief of a universal idle limit in the following months, the same as ranking users by past idle time and more than twice a random group of the same size. Short stays that began earlier in the day, not afternoon top-ups, were the most frequent origin of observed transitions into long-dwell idling, also when the groups were defined from earlier data only, when transitions were matched on their distance from long-dwell behavior (with a smaller difference), and when short stays were split by arrival time without any clustering. This arrival-time association, rather than the exact five-archetype partition of identifiable, regular users, is the robust behavioral finding.

Mapper did not outperform simpler methods in prediction, early warning, or operational targeting, and its ranking of users between groups, although different from a Gaussian mixture's, was reproduced by label entropy among nearest neighbors without the graph. The graph also displays which behavioral groups border each other, but this display was not tested against a control, and the results do not establish that it provides greater operational value. In public charging data from Palo Alto and South Korea the workplace archetypes did not transfer, whereas the concentration of idle time and the gain from targeting replicated where idle time is recorded. Archetypes should therefore be derived for each setting, while the claim-audit protocol and its code can be reused as they are. We recommend Mapper as an interpretive layer, used alongside a simple baseline, for weakly separated, repeated-event behavioral data with hundreds of entities or more. Future work should test the framework on residential and fleet charging and in other regions, evaluate idle-limit policies in field trials, and test with operators whether the graph improves their decisions.

\section*{Code and Data Availability}
All three datasets are public: the ACN data are available from \url{https://ev.caltech.edu/dataset} \citep{lee2019acndata}, the Palo Alto data from the City of Palo Alto open data portal \citep{paloalto2021ev}, and the South Korean data from the repository given in \citet{baek2024dataset}. The code that reproduces every number, table and figure, including the claim-audit protocol, is available from the corresponding author on request. The code package lists the order in which the scripts are run and the expected outputs, and a check script compares the numbers quoted in the text with the outputs.

\FloatBarrier
\clearpage
\setcounter{section}{0}
\setcounter{subsection}{0}
\setcounter{subsubsection}{0}
\setcounter{table}{0}
\setcounter{figure}{0}
\renewcommand{\thesection}{S\arabic{section}}
\renewcommand{\thetable}{S\arabic{table}}
\renewcommand{\thefigure}{S\arabic{figure}}
\renewcommand{\theHsection}{supp.\arabic{section}}
\renewcommand{\theHtable}{supp.\arabic{table}}
\renewcommand{\theHfigure}{supp.\arabic{figure}}

\section*{Supplementary Material for: Who idles at the charger? Concentration of idle time, transitions into idling and what transfers across electric vehicle charging settings}

This supplement gives the methods and results of the robustness and sensitivity analyses that are summarized in the main text. Section, table, and figure numbers that start with S refer to this supplement; all others refer to the main text.

\section{Additional methods}
\label{S-supp:methods}

\subsection{Mapper parameter selection and sensitivity}
\label{S-supp:mapper_grid}
Seventy-five configurations were evaluated, combining five cover resolutions (10, 15, 20, 25 and 30 intervals per lens dimension), three overlaps (30\%, 40\% and 50\%) and five DBSCAN radii ($\varepsilon$ = 0.5, 0.7, 0.9, 1.1 and 1.3), with \texttt{min\_samples} fixed at 5. Among the configurations that covered at least 85\% of profiles and formed a single connected graph, the one with the finest resolution (the largest number of nodes) was selected. This rule selected 15 intervals per dimension, 50\% overlap and $\varepsilon = 1.3$.
For each of the 75 Mapper configurations, archetypes were derived with the same procedure, and the resulting user labels were compared with those of the selected configuration using the ARI. Coverage, graph size and the number of connected components were also recorded. This analysis follows the motivation of \citet{carriere2018mapper}, who showed that Mapper outputs can vary substantially with these choices. We also varied the minimum number of sessions per profile (5, 10 and 20), rebuilt the graph and archetypes, and compared the labels with the main solution using the ARI over common users.

\subsection{Statistical description of archetypes}
\label{S-supp:stats_method}
Differences among archetypes in each descriptor were summarized using the Kruskal--Wallis test \citep{kruskal1952ranks} with the epsilon-squared effect size, and $p$-values were adjusted using the Benjamini--Hochberg procedure \citep{benjamini1995fdr}. Because the archetypes are derived from these same descriptors, such tests are biased toward significance \citep{gao2024selective}. They are therefore used to describe how strongly each descriptor separates the archetypes, not as evidence that the archetypes exist; that evidence comes from the stability, held-out and null-model analyses. Charging frequency, which was not used in clustering, was tested in the same way. The association between archetype and campus was tested with a chi-squared test and summarized by Cram\'er's $V$.

\subsection{Comparison with classical clustering}
The covered users were also clustered directly with K-means, Ward agglomerative clustering and DBSCAN on the same standardized nine descriptors, with five clusters for the first two methods and $\varepsilon = 1.3$ and \texttt{min\_samples} = 5 for DBSCAN. Each solution was summarized with the three internal indices above, and its agreement with the Mapper archetypes was measured by the ARI and the normalized mutual information (NMI).

\subsection{Persistent homology and null models}
Persistent homology \citep{edelsbrunner2002persistence} was used to test whether the behavioral space contains topological structure beyond what would be expected by chance. Vietoris--Rips persistence diagrams were computed for dimensions $H_0$ (connected components) and $H_1$ (loops) using Ripser \citep{tralie2018ripser}. The test statistic was the maximum finite lifetime in each dimension. Two null models were used, each with 200 datasets of the same size: a column-permutation null, which keeps each descriptor's distribution but removes all dependence between descriptors, and a Gaussian null with the same covariance matrix as the data, which keeps the linear correlations but removes any non-Gaussian structure. Empirical $p$-values were computed as $(r+1)/(N+1)$, where $r$ is the number of null values at least as large as the observed one.

\subsection{Sessions without a user identifier}
Sessions without a user identifier, and identified users with fewer than five sessions, were compared with the sessions analyzed on session-level medians and on the idle share of connected time (Section~\ref{S-supp:selection}).

\subsection{Coverage bias}
\label{S-sec:coverage_method}
Covered and uncovered profiles were compared on each descriptor using the Mann--Whitney $U$ test with Benjamini--Hochberg adjustment and rank-biserial correlation as the effect size. This shows whether the archetypes describe the whole analytical dataset or mainly the users represented in the graph.

\subsection{Cross-archetype membership}
Users whose node memberships span more than one archetype (confidence below 1.0) were compared with users with unanimous membership using the same tests. The archetype pairs that share the most users were also counted, to show where in the behavioral space the transitions occur.

\subsection{Sensitivity to the COVID-19 period}
Workplace attendance changed sharply from March 2020. The full pipeline was therefore rerun using only sessions before 1 March 2020, and the resulting labels were compared with the main analysis using the ARI over profiles present in both runs.

\subsection{Locality in other geometries}
\label{S-supp:locality_method}
To test whether the locality of change is specific to the Mapper graph, the transitions of the prospective test were measured in four geometries: shortest-path distance on the historical Mapper graph, Euclidean distance in the nine standardized descriptors, Euclidean distance in the two-dimensional PCA lens, and shortest-path distance on a symmetric ten-nearest-neighbor graph of the historical profiles (each quarterly profile positioned at its nearest historical profile). Because these distances have different scales, each transition was scored by the percentile rank of the distance to its true destination among the distances to all destinations observed in the same quarter pair (0 for the nearest, 0.5 for a random destination; ties counted as half). Mean percentiles were compared with a user-level bootstrap (1{,}000 resamples).

\subsection{COVID-19 as a natural experiment}
\label{S-supp:covid_method}
The campuses moved largely to remote work in March 2020, and charging resumed gradually in 2021. We compared a pre-shutdown window (September 2019 to February 2020) with a return window (March to mid-September 2021, the end of the data) and recorded which users returned, whether the return rate differed by archetype (chi-squared test), and whether returning users kept their archetype. As baselines for normal drift, the same comparison was made between two consecutive pre-pandemic six-month windows (September 2018 to February 2019 and March to August 2019) and between two windows of the same season twelve months apart (September 2018 to February 2019 and September 2019 to February 2020). Persistence rates were compared with Fisher's exact test; because some users appear in more than one comparison, these tests are descriptive.

\subsection{Idle-limit audit and threshold sensitivity}
\label{S-supp:threshold_method}
As a check, the occupancy of 300 random intervals per site was recomputed directly from session overlaps, and the busy-time overlap of 500 random sessions was recomputed interval by interval; both agreed with the main calculation to within rounding (maximum occupancy difference 0.09 vehicles; 592.30 versus 592.35 busy port-hours). Because the 80\% threshold and the port counts are choices, the full-period and out-of-sample results were recomputed with thresholds of 70\% and 90\% and with a Caltech capacity of 46 ports, its median monthly number of spaces in use before March 2020.

\subsection{Prospective test}
\label{S-supp:prospective_method}
Because the reference graph above is built from full-period profiles, which include the later quarters, the trajectory analysis is retrospective. To test whether the confidence score anticipates future changes, we repeated the analysis with information available at a fixed date only. Profiles were built from sessions before 1 July 2019, and the full pipeline (standardization, PCA lens, Mapper graph with the same parameters, graph-constrained Ward clustering with five archetypes) was fitted to them. Quarterly profiles for the third and fourth quarters of 2019 and the first quarter of 2020, all after the cut-off, were standardized with the historical scaling and placed on this historical graph as above. For each quarter-to-quarter transition, the placement confidence of the earlier quarter was used to predict a change of archetype in the next one, and its predictive value was summarized by the area under the ROC curve (AUC), with 95\% intervals from 1{,}000 bootstrap resamples of users. As a conventional baseline, K-means with five clusters was fitted to the same historical profiles, and the same quarterly profiles were assigned to the nearest centroid. Two K-means uncertainty scores were evaluated: the relative margin between the distances to the nearest and second-nearest centroids, $(d_2 - d_1)/(d_2 + d_1)$, and the share of the ten nearest historical profiles that carry the assigned K-means label, which mirrors the Mapper placement rule. We also recorded how often users who switched moved to the runner-up archetype (Mapper) or to the second-nearest centroid (K-means). Because each method's switching is defined by its own groups, these AUCs refer to different endpoints and their difference is descriptive. For a direct comparison, all three scores were also evaluated against two endpoints shared by both methods: a rise of at least 1~h in the user's median idle time from one quarter to the next, and a change of the standardized descriptor profile in the top quarter of all quarter-to-quarter changes. For these shared endpoints, differences in AUC between scores were assessed with a paired user-level bootstrap. Both endpoints are computed from the same descriptors that define the profiles, so the test asks whether an uncertainty score anticipates change in those descriptors; it is a check of the scores, not a full model of behavior change.

Table~\ref{S-tab:train_test} lists, for each step of the prospective tests, which data it used and what was fitted or fixed in advance.

\begin{table}[!htbp]
\centering
\small
\caption{Information used at each step of the prospective tests (early warning, prospective switching, historical feeder replication and out-of-sample targeting). ``Before cut-off'' means sessions before 1 July 2019; ``after cut-off'' means quarterly profiles from the third quarter of 2019 to the first quarter of 2020 (targeting: sessions from July 2019 to February 2020).}
\label{S-tab:train_test}
\begin{adjustbox}{max width=\textwidth}
\begin{tabular}{>{\raggedright\arraybackslash}p{4.0cm}>{\raggedright\arraybackslash}p{3.0cm}>{\raggedright\arraybackslash}p{7.0cm}}
\hline
Step & Data used & Fitted or fixed \\
\hline
User profiles and standardization & Before cut-off & Means and standard deviations fitted on historical profiles; later profiles scaled with them \\
PCA lens, Mapper graph & Before cut-off & Fitted on historical profiles; Mapper settings (15 intervals, 50\% overlap, $\varepsilon = 1.3$) fixed from the full-period selection \\
Archetypes (graph-constrained Ward) & Before cut-off & Fitted on historical profiles; number of archetypes ($k = 5$) fixed from the full-period analysis \\
Long-dwell and short-stay groups & Before cut-off & Defined by historical medians (highest idle time; connection below 6~h) \\
K-means and Gaussian mixture baselines & Before cut-off & Fitted on the same historical profiles \\
Targeting selections & Before cut-off & Every rule selects users from historical sessions only \\
Placement of later profiles & After cut-off & Placed on the fixed historical graph; nothing refitted \\
Outcomes (switching, moves to long-dwell, shared endpoints, busy-time relief) & After cut-off & Observed only after the cut-off \\
Names of historical archetypes & Full period & Used for reporting only (majority full-period label of the same users); not used in any score or outcome \\
\hline
\end{tabular}
\end{adjustbox}
\end{table}

\subsection{Out-of-sample targeting rules}

\label{S-supp:targeting_method}
The analysis above selects the long-dwell archetype from the full period and evaluates the policy on the same sessions. To compare targeting rules fairly, every rule selected users from sessions before 1 July 2019 only, and the potential busy-time relief of a 1~h limit was evaluated on sessions from July 2019 to February 2020, before the COVID-19 shutdown. The rules were: (i) the long-dwell archetype of the historical Mapper graph from the prospective test (the archetype with the highest median idle time), whose size set a common budget of users; (ii) K-means with five clusters on the same historical profiles, taking the cluster with the largest total historical idle time and filling it to the budget with users closest to the cluster centroids, and, as a second variant, the cluster with the highest median idle time; (ii-b) a K-means idle-risk score that does not depend on choosing one cluster, in which each user's soft membership in the K-means clusters (Gaussian weights on squared centroid distances, with the median squared distance to the nearest centroid as bandwidth) is multiplied by each cluster's mean historical idle port-hours per user, and the highest-scoring users are selected; (iii) a simple rule that takes the users with the most historical idle port-hours, and a variant ranked by median idle time per session; and (iv) 500 random sets of the same size drawn from the historical profiles. Busy intervals were recomputed from the observed occupancy of the evaluation period. Uncertainty was estimated with a day-level bootstrap (2{,}000 resamples), which also gives paired intervals for the difference between each rule and the Mapper selection.

\subsection{Comparison with a Gaussian mixture}
\label{S-supp:gmm_detail}
 Because the main claimed benefit of Mapper is soft, overlapping membership, we also compared it with the most common soft-membership alternative, a Gaussian mixture model (GMM) with full covariance matrices, fitted to all 656 standardized profiles (ten initializations). The Bayesian information criterion (BIC) was computed for two to eight components, and the five-component model was compared with the archetypes; its components were matched to archetypes by maximum overlap (Hungarian algorithm). The comparison covered each property claimed for Mapper: stability under the same 80\% subsampling; the users flagged as uncertain (Mapper confidence below 1, GMM largest posterior below 0.9, and the same number of most uncertain users from each method); the labels given to the 77 irregular users outside the Mapper graph; the pairs of groups that share users (a GMM component counted when its posterior was at least 0.05); whether those pairs anticipate the pairs between which users later moved, measured by the Spearman correlation over the ten pairs, each method in its own labels and using the pre-shutdown quarterly transitions of Section~\ref{M-sec:trajectory_method}; the midday versus afternoon short-stay contrast; and, with a GMM fitted to the historical profiles, the prospective shared endpoints.

\subsection{Busy intervals and port counts}
\label{S-supp:busy_detail}
 The freed port-hours matter most when a site is busy. For each site, port occupancy was computed at one-minute resolution from all sessions, including those without a user identifier, and averaged over 15-minute intervals. An interval was labeled busy when its mean occupancy was at least 80\% of the site's ports (54 at Caltech and 52 at JPL, counted as distinct parking spaces in the data). The port count was stable at JPL, where 52 distinct spaces were used in every month from October 2018 to February 2020. At Caltech, between 42 and 54 spaces were used per month in that period, so the threshold based on 54 ports is conservative there in most months. Busy intervals were defined from the observed, baseline occupancy, so the busy-time results estimate potential relief under the congestion that actually occurred, not a simulated reduction in congestion. The freed time of each session was intersected with the busy intervals at one-minute resolution. For each scenario we report the total freed port-hours, the freed port-hours that fall in busy intervals, and the mean weekday occupancy profile before March 2020. The simulation does not model drivers who would use the freed ports, so freed port-hours are an upper bound on the capacity that the policy makes available. Because the 80\% threshold and the port counts are choices, the results were also recomputed with thresholds of 70\% and 90\% and with a Caltech capacity of 46 ports (Section~\ref{S-supp:threshold_method}).

\subsection{Palo Alto replication}
\label{S-supp:pa_detail}
 To test which findings depend on the ACN workplace setting, we replicated selected analyses on a second dataset: the pipeline was applied without change to public charging records from the City of Palo Alto, California \citep{paloalto2021ev}. The open dataset contains 259{,}415 sessions at city-operated ChargePoint stations from July 2011 to December 2020. We used sessions from 1 January 2018 to 29 February 2020, which overlaps the ACN period and ends before the COVID-19 shutdown. Each record contains the start time in local time, the total connection duration, the charging time, the delivered energy, the station and port, and a driver identifier. Charging completion was set to the start time plus the charging time, and idle time to the connection duration minus the charging time. \revf{Because Palo Alto reports the time spent charging rather than the time of the last current draw, its charging duration excludes pauses within a session and can be slightly shorter than the ACN charging window for the same behavior.} The cleaning rules, the minimum of five sessions per profile, the nine descriptors, the Mapper settings, graph-constrained clustering and the confidence score were the same as for ACN, and no parameter was tuned on the new data. The tests repeated those of the main analysis where the data allow: the choice of the number of groups, subsample stability (20 subsamples of 80\% of profiles), comparison with a Gaussian mixture, quarterly transitions on the full-period graph, the early-warning contrast for all profiles outside the long-dwell group (Palo Alto has no midday short-stay group, so the tested population differs from ACN), and the idle-limit what-if with a 1~h grace period against 200 random sets of the same size. The early-warning test was run twice, as for ACN: retrospectively on the full-period graph, and prospectively on a graph built from sessions before 1 July 2019, with quarterly profiles from July 2019 to February 2020 placed on it. In the prospective test the long-dwell group was the historical archetype with the highest median idle time among those containing at least 2\% of users, and the vote share was compared with the same simpler signals as for ACN. Because the Palo Alto stations are spread over several public sites with no reliable port capacity, freed port-hours were not restricted to busy intervals. Finally, to ask whether the ACN archetypes transfer, Palo Alto profiles were standardized with the ACN means and standard deviations and placed on the fixed ACN graph with the ten-nearest-neighbor vote used for new profiles. A Palo Alto profile was counted as inside the ACN behavior space when its distance to the nearest covered ACN profile was below the 95th percentile of the corresponding distances among ACN profiles.

\subsection{Re-selected settings and slow chargers in the replications}
\label{S-supp:reselect}

The replications applied the ACN Mapper settings unchanged. As a sensitivity check, the ACN selection rule was applied to each replication dataset: the same 75 settings were evaluated on that dataset's profiles, and among those covering at least 85\% of profiles in a single connected graph the one with the most nodes was selected. The five-archetype clustering, the confidence score and a five-component Gaussian mixture were then recomputed with the selected settings, and the labels were compared with those of the fixed settings by ARI over the users covered in both. In Palo Alto 17 settings met the rule and the one selected used 30 intervals, 50\% overlap and $\varepsilon = 1.1$ (65 nodes, 190 edges, 88.5\% coverage); 45.8\% of users lay between archetypes, against 7.2\% with a mixture posterior below 0.9, the smallest of five groups had 77 users, and the labels agreed with those of the fixed settings with an ARI of 0.34. In South Korea two settings met the rule and the one selected used 20 intervals, 50\% overlap and $\varepsilon = 1.3$ (99 nodes, 312 edges, 86.4\% coverage); 24.7\% of users lay between archetypes, against 20.2\% with a posterior below 0.9, the smallest group had 50 users, and the ARI with the fixed-setting labels was 0.42.

Because charger type could drive the South Korean groups, the South Korean analysis was also repeated on the 57{,}403 sessions at slow chargers, with all other choices unchanged. This gave 652 profiles and a single connected graph with 35 nodes covering 88.8\% of them. The smallest group had five users from five groups onward, so four groups were supported; they separated by session length and arrival time. Five-group stability was 0.51 (median ARI). 34.9\% of Mapper users lay between archetypes, against 11.7\% with a posterior below 0.9, the mixture labeled 97\% of the 73 users outside the graph confidently, and users kept their archetype in 75.4\% of 564 quarterly transitions, against 30.9\% by chance.

\FloatBarrier
\section{Additional results}
\label{S-supp:results}

\subsection{Dataset characteristics}
The 656 user profiles span a wide range of charging behavior (Table~\ref{S-tab:descriptives}). The median profile delivered 11.2~kWh per session, remained connected for 6.0~h and was idle for 1.2~h of that time. Behavior differed between campuses. JPL users, who park in an employee-only facility, arrived earlier (median 08:03 versus 10:53 local time), stayed connected longer and charged more often than Caltech users.

\begin{table}[t]
\centering
\caption{Descriptive statistics of the 656 user profiles: median and interquartile range overall, and medians by campus.}
\vspace{12pt}
\label{S-tab:descriptives}
\begin{adjustbox}{max width=\textwidth}
\begin{tabular}{lccc}
\hline
Descriptor & All: median (IQR) & Caltech ($n=262$) & JPL ($n=394$) \\
\hline
Charging energy (kWh) & 11.16 (6.76--17.82) & 9.33 & 12.05 \\
Connection duration (h) & 6.02 (3.50--8.71) & 5.17 & 6.88 \\
Charging duration (h) & 3.06 (1.96--4.49) & 2.22 & 3.47 \\
Idle duration (h) & 1.15 (0.06--3.73) & 0.90 & 1.30 \\
Charging power (kW) & 4.09 (2.93--5.73) & 4.39 & 3.82 \\
Charging ratio & 0.76 (0.48--0.98) & 0.77 & 0.76 \\
Arrival hour (local) & 9.41 (7.68--12.88) & 10.88 & 8.05 \\
Arrival-hour variability (h) & 2.25 (1.41--3.12) & 2.30 & 2.21 \\
Charging-energy variability (kWh) & 3.92 (2.06--8.77) & 3.47 & 4.39 \\
Sessions per week$^{a}$ & 0.84 (0.39--1.53) & 0.64 & 0.91 \\
\hline
\multicolumn{4}{l}{\footnotesize $^{a}$ Not used to build the archetypes.}
\end{tabular}
\end{adjustbox}
\end{table}

\subsection{Choice of the number of archetypes}
The internal indices favored three archetypes, which gave the highest silhouette coefficient (0.377) and Calinski--Harabasz score (70.1) and the lowest Davies--Bouldin index (0.977) among two to eight archetypes (Table~\ref{S-tab:k_selection}). Three archetypes were also the most stable solution, with a median ARI of 0.73 across 50 subsamples. Beyond three, the indices changed little, while the smallest archetype shrank to three nodes at six or more archetypes.

\begin{table}[t]
\centering
\caption{Choice of the number of archetypes. Internal indices are computed on the 99 node profiles of the graph-constrained Ward solution. Stability is the median (interquartile range) ARI between labels from 50 random 80\% subsamples and the full-data labels.}
\vspace{12pt}
\label{S-tab:k_selection}
\begin{adjustbox}{max width=\textwidth}
\begin{tabular}{cccccc}
\hline
$k$ & Silhouette & Davies--Bouldin & Calinski--Harabasz & Mapper stability (ARI) & K-means stability (ARI) \\
\hline
2 & 0.315 & 1.007 & 45.6 & -- & -- \\
3 & 0.377 & 0.977 & 70.1 & 0.73 (0.63--0.78) & 0.99 \\
4 & 0.314 & 1.232 & 62.2 & 0.60 (0.56--0.64) & 0.70 \\
5 & 0.310 & 1.177 & 59.2 & 0.63 (0.56--0.68) & 0.59 \\
6 & 0.323 & 1.017 & 56.4 & 0.55 (0.52--0.64) & 0.84 \\
7 & 0.316 & 0.990 & 56.8 & -- & -- \\
8 & 0.313 & 0.979 & 55.3 & -- & -- \\
\hline
\end{tabular}
\end{adjustbox}
\end{table}

\subsection{Statistical description of archetypes}
All nine descriptors differed across archetypes (Table~\ref{S-tab:statistical_tests}). Connection duration ($\varepsilon^2 = 0.70$), idle duration ($0.69$) and charging ratio ($0.64$) separated the archetypes most strongly, followed by arrival hour, power, energy and energy variability ($0.55$--$0.57$). As explained in Section~\ref{S-supp:stats_method}, these tests are descriptive, because the archetypes were built from the same descriptors. Charging frequency, which was not used in clustering, also differed across archetypes, though with a much smaller effect ($\varepsilon^2 = 0.09$).

\begin{table}[t]
\centering
\caption{Kruskal--Wallis comparison of the descriptors across the five archetypes (579 covered user profiles). Because the archetypes are derived from the first nine descriptors, these tests describe separation rather than validate the archetypes.}
\vspace{12pt}
\label{S-tab:statistical_tests}
\begin{adjustbox}{max width=\textwidth}
\begin{tabular}{lccc}
\hline
Descriptor & $H$ & Adjusted $p$ & $\varepsilon^2$ \\
\hline
Connection duration (h) & 407.2 & $7.9\times10^{-86}$ & 0.70 \\
Idle duration (h) & 396.9 & $6.4\times10^{-84}$ & 0.69 \\
Charging ratio & 367.9 & $8.0\times10^{-78}$ & 0.64 \\
Arrival hour (local) & 329.5 & $1.2\times10^{-69}$ & 0.57 \\
Charging power (kW) & 327.9 & $2.1\times10^{-69}$ & 0.57 \\
Charging-energy variability (kWh) & 327.1 & $2.5\times10^{-69}$ & 0.57 \\
Charging energy (kWh) & 318.3 & $1.8\times10^{-67}$ & 0.55 \\
Charging duration (h) & 278.0 & $7.5\times10^{-59}$ & 0.48 \\
Arrival-hour variability (h) & 130.2 & $4.0\times10^{-27}$ & 0.23 \\
Sessions per week$^{a}$ & 51.0 & $2.2\times10^{-10}$ & 0.09 \\
\hline
\multicolumn{4}{l}{\footnotesize $^{a}$ Not used to build the archetypes.}
\end{tabular}
\end{adjustbox}
\end{table}

\subsection{Comparison with classical clustering}
K-means and Ward clustering of the covered users produced partitions that agreed moderately with the Mapper archetypes (ARI 0.62 and 0.47; Table~\ref{S-tab:clustering_comparison}). K-means achieved slightly better internal indices (silhouette 0.253 versus 0.236), as expected for a method that directly optimizes compactness in the feature space. DBSCAN with the same parameters used inside Mapper found only two clusters and agreed poorly with the archetypes (ARI 0.01).

\begin{table}[t]
\centering
\caption{Mapper archetypes compared with classical clustering of the same covered profiles on the same standardized descriptors. Internal indices for DBSCAN exclude noise points.}
\vspace{12pt}
\label{S-tab:clustering_comparison}
\begin{adjustbox}{max width=\textwidth}
\begin{tabular}{lccccccc}
\hline
Method & Clusters & Noise & Silhouette & DB & CH & ARI & NMI \\
\hline
Mapper archetypes & 5 & 0 & 0.236 & 1.531 & 221.8 & -- & -- \\
K-means & 5 & 0 & 0.253 & 1.316 & 254.4 & 0.62 & 0.68 \\
Ward (users) & 5 & 0 & 0.207 & 1.407 & 219.3 & 0.47 & 0.58 \\
DBSCAN (eps=1.3) & 2 & 26 & 0.308 & 0.691 & 27.3 & 0.01 & 0.04 \\
\hline
\multicolumn{8}{l}{\footnotesize DB: Davies--Bouldin; CH: Calinski--Harabasz; ARI and NMI are measured against the Mapper archetypes.}
\end{tabular}
\end{adjustbox}
\end{table}

\subsection{Robustness}
\begin{figure}[!htbp]
    \centering
    \includegraphics[width=\textwidth]{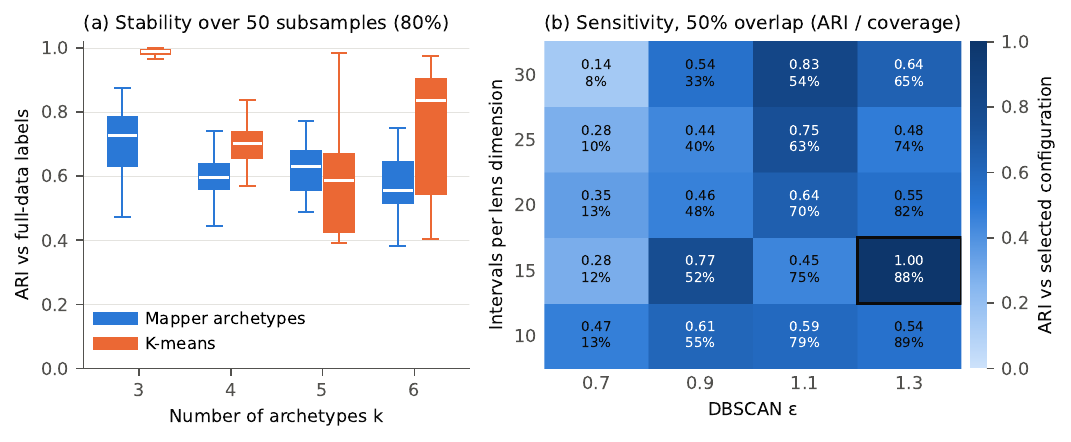}
    \caption{Robustness. (a) ARI between labels from 50 random 80\% subsamples and the full-data labels, for Mapper archetypes and K-means, by number of clusters. (b) ARI with the selected configuration (outlined) and coverage for each cover resolution and DBSCAN radius at 50\% overlap. $\varepsilon = 0.5$ is omitted because it produced fewer than five nodes.}
    \label{S-fig:stability}
\end{figure}

Across 50 random subsamples of 80\% of the profiles, Mapper coverage ranged from 79.8\% to 87.4\% (median 84.2\%). The five-archetype labels agreed with the full-data labels with a median ARI of 0.63 (Fig.~\ref{S-fig:stability}a). When the 20\% of profiles left out of each subsample were assigned to the nearest subsample archetype, they matched their full-data labels with a median ARI of 0.64 (interquartile range 0.57--0.68). Archetypes learned from one set of users therefore describe new users about as well as they reproduce themselves.

Parameter sensitivity is shown in Fig.~\ref{S-fig:stability}b. Small radii ($\varepsilon \le 0.7$) produced sparse graphs with low coverage, and $\varepsilon = 0.5$ produced fewer than five nodes in every setting. In the neighborhood of the selected configuration (10--20 intervals, at least 40\% overlap and $\varepsilon \ge 1.1$), the labels agreed with the selected solution with a median ARI of 0.59 (minimum 0.45).

Restricting the data to sessions before March 2020 removed 10,578 sessions (17\% of the cleaned data) and left 558 profiles. The archetypes derived from this subset agreed with the main analysis with an ARI of 0.55 over the 470 profiles present in both, which is similar to the agreement between random subsamples. The structure is therefore not an artifact of the COVID-19 period.

Raising the minimum number of sessions per profile from 5 to 10 and 20 left 542 and 417 profiles. The graph remained a single connected component covering 86.3\% and 74.1\% of them, and the archetypes agreed with the main solution with an ARI of 0.73 and 0.78 over common users. The long-dwell archetype was the most robust: in both cases it recovered 94\% of the A5 users present, and 96\% to 99\% of its members belonged to A5.

\paragraph{Stability of the A3--A4 split}\label{S-supp:split} Because the midday transition finding depends on the split between afternoon top-ups (A3) and midday short stays (A4), the split was checked in 50 further subsamples of 80\% of the profiles (\texttt{split\_stability.py}). The five-archetype pipeline was rerun on each, and the split counted as recovered when the full-data A3 and A4 users fell mainly in different subsample groups, neither of which was the group holding most A5 users. It was recovered in 39 of 50 subsamples (78\%). In the median subsample, 57\% of A3 users and 68\% of A4 users shared their group's majority label, and 25\% of A4 users joined the group holding most A3 users. The split is therefore moderately stable, in line with the overall stability of the five archetypes, and the transition finding should be read with this in mind; it also replicated on the historical graph (Section~\ref{M-sec:trajectory_results}).

\subsection{Persistent homology}
\begin{figure}[!htbp]
    \centering
    \includegraphics[width=\textwidth]{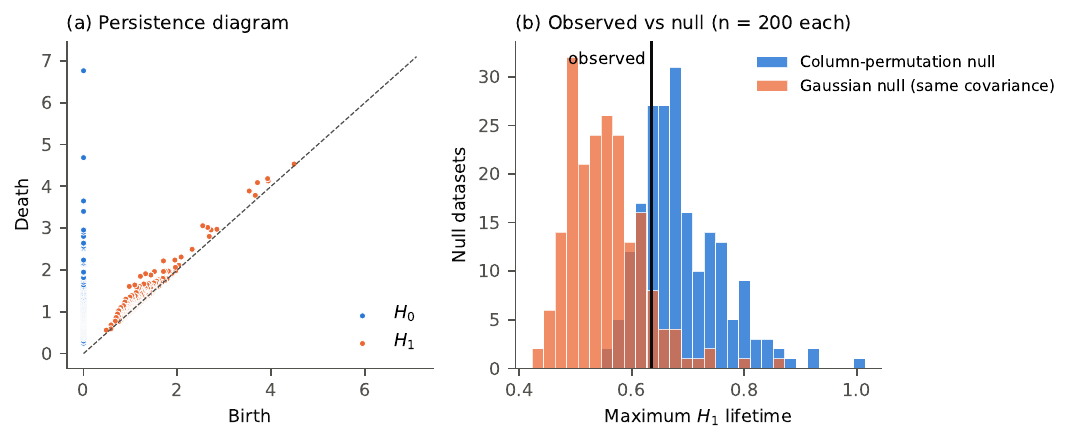}
    \caption{Persistent homology of the standardized profiles. (a) Vietoris--Rips persistence diagram for $H_0$ and $H_1$. (b) Maximum $H_1$ lifetime for 200 column-permutation and 200 Gaussian (same covariance) null datasets, with the observed value.}
    \label{S-fig:persistent_homology}
\end{figure}

The persistence diagram contains 392 $H_1$ features, all of them short-lived (Fig.~\ref{S-fig:persistent_homology}a). The longest $H_1$ lifetime (0.63) was not unusual compared with either null model (column-permutation null mean 0.69, $p = 0.80$; Gaussian null mean 0.55, $p = 0.09$; Fig.~\ref{S-fig:persistent_homology}b). There is thus no evidence of persistent one-dimensional loops in the Vietoris--Rips filtration of the profiles under the two null models. In contrast, the longest finite $H_0$ lifetime (6.76) exceeded both nulls (permutation mean 5.46, $p = 0.025$; Gaussian mean 2.94, $p = 0.005$). This indicates that some profiles or groups are more separated than would be expected from the marginal distributions or the covariance alone. These tests concern the point cloud of profiles and are distinct from the cycle structure of the Mapper graph. The graph itself contains many short cycles (its cycle rank, edges minus nodes plus components, is 214), which arise from the overlapping cover and describe local redundancy in the summary rather than large-scale loops in the data. Together, the results are consistent with a single connected behavioral space with a dense core, extended branches and some well-separated regions at its extremes, but they do not establish that the space has no loops at all.

\subsection{Coverage bias and cross-archetype membership}
\label{S-sec:coverage_results}
Seventy-seven profiles (11.7\%) were not covered by the Mapper graph (41 from Caltech and 36 from JPL). Uncovered profiles were markedly less regular than covered ones, with higher variability in arrival time (rank-biserial $r = -0.43$) and in charging energy ($r = -0.30$; Table~\ref{S-tab:coverage_cross}). They also arrived later, drew more energy at higher power and stayed connected longer ($|r| = 0.21$--$0.26$). Idle duration, charging ratio and charging frequency did not differ. Uncovered users are therefore mainly irregular users whom DBSCAN treats as noise. Assigned to the nearest archetype, they spread across all five (12 to 24 per archetype), so their exclusion does not remove any archetype.

Of the 579 covered profiles, 415 (71.7\%) had unanimous memberships, and 164 (28.3\%) belonged to nodes of more than one archetype. Sixty ties were resolved by the nearest-centroid rule. Cross-archetype users stayed connected for shorter periods ($r = -0.29$), idled less ($r = -0.25$), arrived later ($r = 0.24$) and had higher charging ratios ($r = 0.23$) than unanimous users (Table~\ref{S-tab:coverage_cross}). Their charging frequency did not differ.

The archetype pairs sharing the most users were A3--A4 (57 users), A4--A5 (38) and A2--A3 (35). Transitions are therefore concentrated within the short-stay group and along the path from short stays to long-dwell idling. Users in the A4--A5 overlap are of particular practical interest, because their behavior lies between moderate and heavy idling.

\begin{table}[t]
\centering
\small
\caption{Coverage bias and cross-archetype membership. Left: covered ($n=579$) versus uncovered ($n=77$) profiles. Right: cross-archetype ($n=164$) versus unanimous ($n=415$) profiles. Values are medians; $r$ is the rank-biserial correlation (negative: first group lower); $p$ values are Benjamini--Hochberg adjusted.}
\vspace{12pt}
\label{S-tab:coverage_cross}
\begin{adjustbox}{max width=\textwidth}
\begin{tabular}{lcccc@{\hspace{1.2em}}cccc}
\hline
 & \multicolumn{4}{c}{Covered vs uncovered} & \multicolumn{4}{c}{Cross-archetype vs unanimous} \\
Descriptor & Cov. & Unc. & $r$ & $p$ & Cross & Unan. & $r$ & $p$ \\
\hline
Charging energy (kWh) & 10.67 & 13.74 & -0.22 & 0.003 & 11.77 & 9.85 & 0.10 & 0.067 \\
Connection duration (h) & 5.84 & 7.63 & -0.23 & 0.003 & 4.68 & 6.81 & -0.29 & $4.3\times10^{-7}$ \\
Charging duration (h) & 3.00 & 4.04 & -0.21 & 0.004 & 3.02 & 2.94 & -0.02 & 0.700 \\
Idle duration (h) & 1.16 & 1.13 & -0.05 & 0.509 & 0.50 & 1.38 & -0.25 & $1.1\times10^{-5}$ \\
Charging power (kW) & 3.84 & 5.45 & -0.21 & 0.004 & 4.43 & 3.49 & 0.17 & 0.002 \\
Charging ratio & 0.76 & 0.73 & -0.01 & 0.930 & 0.86 & 0.70 & 0.23 & $3.3\times10^{-5}$ \\
Arrival hour (local) & 9.28 & 11.19 & -0.26 & 0.0006 & 10.11 & 8.80 & 0.24 & $3.3\times10^{-5}$ \\
Arrival-hour variability (h) & 2.20 & 3.87 & -0.43 & $7.1\times10^{-9}$ & 2.48 & 2.02 & 0.18 & 0.001 \\
Charging-energy variability (kWh) & 3.61 & 6.97 & -0.30 & $7.9\times10^{-5}$ & 4.25 & 3.34 & 0.12 & 0.042 \\
Sessions per week$^{a}$ & 0.85 & 0.65 & 0.11 & 0.156 & 0.76 & 0.88 & -0.08 & 0.137 \\
\hline
\multicolumn{9}{l}{\footnotesize $^{a}$ Not used to build the archetypes.}
\end{tabular}
\end{adjustbox}
\end{table}

\subsection{Locality in other geometries}
Locality was not specific to the graph (Table~\ref{S-tab:locality}). Ranked against all destinations of the same quarter pair, the true destination had a mean percentile of 0.12 on the Mapper graph, 0.05 in the nine-descriptor space, 0.07 in the PCA lens and 0.09 on a ten-nearest-neighbor graph, all far below the 0.5 expected for a random destination. The Mapper graph was the least local of the four (difference from the descriptor space 0.07, 0.06 to 0.09), in part because its coarse integer distances produce many ties. The finding that users change behavior gradually is therefore a property of the data, which the Mapper graph displays but does not reveal better than simpler geometries.

\begin{table}[t]
\centering
\small
\caption{Locality of quarter-to-quarter change in four geometries, on the historical reference of the prospective test (419 transitions). For each transition, the distance from the earlier position to the true destination is ranked among the distances to all destinations observed in the same quarter pair (0 = closest, 0.5 = random). Intervals: user-level bootstrap 95\%.}
\vspace{12pt}
\label{S-tab:locality}
\begin{adjustbox}{max width=\textwidth}
\begin{tabular}{lccc}
\hline
Geometry & Mean percentile & Nearest decile (\%) & Mapper $-$ geometry \\
\hline
Mapper graph & 0.124 (0.106--0.140) & 62.5 & -- \\
Euclidean (9 descriptors) & 0.050 (0.041--0.060) & 84.7 & 0.07 (0.06 to 0.09) \\
PCA lens (2 components) & 0.067 (0.058--0.078) & 79.7 & 0.06 (0.04 to 0.07) \\
kNN graph (k = 10) & 0.091 (0.077--0.104) & 71.8 & 0.03 (0.02 to 0.05) \\
\hline
\end{tabular}
\end{adjustbox}
\end{table}

\subsection{Prospective test: K-means baseline and shared endpoints}
The K-means baseline performed comparably on its own endpoint. Its centroid margin predicted switching between K-means clusters with an AUC of 0.79 (0.73--0.84), similar to the Mapper confidence for Mapper archetypes; because the two endpoints differ, this comparison is descriptive. The K-means score that mirrors the Mapper placement rule, the label share among the ten nearest historical profiles, was somewhat weaker (AUC 0.74). Switching users moved to the second-nearest centroid in 80\% of cases and to the Mapper runner-up archetype in 72\%.

On the shared endpoints, which do not depend on either method's groups, the picture changed (Table~\ref{S-tab:prospective}). A rise of at least 1~h in median idle time occurred in 17\% of transitions. Mapper confidence did not predict it (AUC 0.52, 0.45--0.59), whereas the K-means centroid margin did weakly (AUC 0.62, 0.55--0.69); the paired difference, $-0.10$ ($-0.18$ to $-0.02$), favored K-means. For large changes of the descriptor profile, all scores were weak (AUC 0.54 to 0.58) and did not differ significantly. Low confidence therefore marks users whose archetype label is unstable because they sit near a boundary, not users whose behavior is about to change. Neither method's uncertainty score is a useful predictor of real behavioral change, and the K-means margin is slightly better for idle-time increases. Because both endpoints are derived from the profile descriptors, this is a test of the uncertainty scores, not a full model of behavior change, which would need covariates that the data do not contain.

\begin{table}[t]
\centering
\small
\caption{Prospective test. Mapper graph and K-means were built from sessions before July 2019 only; quarterly profiles from the third quarter of 2019 to the first quarter of 2020 were placed on them, giving 419 transitions from 255 users. Upper rows: area under the ROC curve (AUC) of each uncertainty score for predicting a change of its own method's group in the next quarter; these endpoints differ between methods, so the differences are descriptive. Lower rows: AUC for two endpoints shared by all scores, a rise in median idle time of at least 1~h and a change of the standardized descriptor profile in the top quarter of all changes. Intervals: user-level bootstrap 95\%.}
\vspace{12pt}
\label{S-tab:prospective}
\begin{adjustbox}{max width=\textwidth}
\begin{tabular}{lccc}
\hline
 & Mapper & K-means & K-means \\
 & (confidence) & (centroid margin) & (KNN vote) \\
\hline
Stayed in same group (\%) & 78.0 & 79.7 & 79.7 \\
AUC, switching of own group & 0.79 (0.74 to 0.84) & 0.79 (0.73 to 0.84) & 0.74 (0.69 to 0.79) \\
\quad Difference (Mapper $-$ K-means) & -- & 0.01 ($-$0.07 to 0.08) & 0.05 ($-$0.02 to 0.13) \\
Switchers moving to runner-up group (\%) & 72 & 80 & -- \\
\hline
\multicolumn{4}{l}{\textit{Shared outcomes (same endpoint for all scores)}} \\
AUC, idle time up by $\geq$1 h (17\%) & 0.52 (0.45 to 0.59) & 0.62 (0.55 to 0.69) & 0.59 (0.53 to 0.65) \\
\quad Difference (Mapper $-$ K-means) & -- & $-$0.10 ($-$0.18 to $-$0.02) & $-$0.07 ($-$0.15 to 0.01) \\
AUC, large profile change (top 25\%) & 0.54 (0.47 to 0.61) & 0.58 (0.51 to 0.65) & 0.57 (0.51 to 0.62) \\
\quad Difference (Mapper $-$ K-means) & -- & $-$0.04 ($-$0.12 to 0.04) & $-$0.03 ($-$0.10 to 0.05) \\
\hline
\end{tabular}
\end{adjustbox}
\end{table}

\subsection{COVID-19 shutdown}
\label{S-supp:covid}
Of the 376 users active between September 2019 and February 2020, 99 (26.3\%) were active again between March and September 2021, and 83 users in the return window were new. The return rate did not differ significantly by archetype (19\% to 36\%; $\chi^2 = 5.8$, $p = 0.22$), so there was no evidence that the shutdown removed any behavior type selectively, although with 39 to 129 users per archetype the test could miss moderate differences. The archetype mix in 2021 was close to that before the shutdown (Fig.~\ref{M-fig:trajectories}a). Returning users, however, changed behavior more than usual. Only 54.5\% kept their archetype and 69.7\% kept their broad group, compared with 79.1\% and 85.5\% between two consecutive pre-pandemic windows ($n = 249$). Because the window gap is longer in the COVID-19 comparison (18 months rather than 6), we also compared two windows of the same season twelve months apart. Persistence fell with the longer gap (71.3\% and 79.2\%, $n = 216$), but archetype persistence after the shutdown was still lower (Fisher's exact $p = 0.005$), whereas the difference in broad-group persistence was not significant ($p = 0.09$). The shutdown therefore changed behavior within the broad groups more than normal drift does, while largely preserving the broad groups. Short-stay users were the least likely to keep their archetype (A3: 9 of 24; A4: 7 of 17), whereas long-dwell idlers mostly remained long-dwell idlers (22 of 33). Across returning users, the median connection time fell from 6.7 to 5.4~h and the median charging time from 3.3 to 2.6~h, while median arrival moved from 09:01 to 09:27. These changes are consistent with shorter or more flexible days on campus after the return.

\subsection{Idle-limit threshold sensitivity}
The idle-limit audit is described in Section~\ref{S-supp:threshold_method}. The idle-limit results did not depend on the busy threshold or the Caltech port count (Table~\ref{S-tab:threshold}). Across thresholds of 70\% to 90\% and Caltech capacities of 54 or 46 ports, the A5-only limit obtained 76\% to 79\% of the universal relief over the full period, random groups 31\% to 33\%, and out of sample the Mapper selection, the idle-time ranking and the K-means score captured between 61\% and 63\% in every setting. Even with 46 ports and a 70\% threshold, Caltech contributed only 21 busy port-hours of potential relief in the evaluation period.

\begin{table}[t]
\centering
\small
\caption{Sensitivity of the idle-limit results (1~h grace period) to the busy threshold and to the Caltech port count (54 distinct spaces, or 46, the median number in use per month before March 2020). Full period: share of the universal limit's busy-time relief obtained by targeting A5 only, and by random sets of the same size (mean of 200). Out of sample: share captured by each rule selected before July 2019 and evaluated from July 2019 to February 2020.}
\vspace{12pt}
\label{S-tab:threshold}
\begin{adjustbox}{max width=\textwidth}
\begin{tabular}{ccrrcccccc}
\hline
 & & \multicolumn{2}{c}{Busy hours} & \multicolumn{2}{c}{Full period (\%)} & \multicolumn{4}{c}{Out of sample (\%)} \\
Caltech ports & Threshold & Caltech & JPL & A5 & Random & Caltech busy h & Mapper & Idle ranking & K-means score \\
\hline
54 & 70\% & 674 & 2,800 & 75.8 & 31.5 & 0 & 61.0 & 62.3 & 60.9 \\
54 & 80\% & 261 & 2,594 & 76.8 & 32.0 & 0 & 61.7 & 62.6 & 61.6 \\
54 & 90\% & 9 & 2,320 & 78.6 & 31.9 & 0 & 62.8 & 63.2 & 62.7 \\
46 & 70\% & 1,048 & 2,800 & 75.8 & 32.5 & 21 & 61.0 & 62.3 & 60.9 \\
46 & 80\% & 744 & 2,594 & 76.7 & 31.4 & 0 & 61.7 & 62.6 & 61.6 \\
46 & 90\% & 394 & 2,320 & 78.4 & 32.5 & 0 & 62.8 & 63.2 & 62.7 \\
\hline
\end{tabular}
\end{adjustbox}
\end{table}

\section{Extended results}
\label{S-supp:extended}
This section gives the full text of results that are summarized in the main text.

\subsection{Gaussian mixture comparison (Section 4.2)}
\textit{Gaussian mixture.} A Gaussian mixture gives every user a membership probability, so it is the natural test of whether the Mapper results need a topological method (Table~\ref{M-tab:gmm}). The BIC kept falling up to seven components, so the mixture did not identify a natural number of groups either. With five components, its partition agreed only moderately with the archetypes (ARI 0.46) and was about as stable (median ARI 0.65 versus 0.63). It also separated short stays partly by time of day, but less sharply (median arrival 12:13 and 13:25 for the components matched to A4 and A3, against 12:00 and 13:54 for the archetypes), and it formed a mixed component, matched to A2, that contained 41 long-dwell idlers.

The two methods differed most in what they mark as uncertain. GMM posteriors were close to 0 or 1: only 11.1\% of covered users had a largest posterior below 0.9, against 28.3\% with Mapper confidence below 1. When the same number of most uncertain users was taken from each method, 60 of 164 were flagged by both, against 46 expected by chance (AUC 0.57). The 77 irregular users that Mapper leaves outside the graph received confident mixture labels (92\% with posterior of at least 0.9), although their low mixture likelihood did identify them (AUC 0.81). In both methods, the pairs of groups that share users anticipated the pairs between which users later moved (Spearman 0.82, $p = 0.004$, with 6 of 10 pairs sharing users for Mapper; 0.68, $p = 0.03$, with 8 of 10 pairs for the mixture). The correlation was higher for Mapper, but with ten pairs and differently defined groups this is an exploratory observation, not an established difference. The midday pathway into long-dwell idling was also visible in mixture labels (12 of 160 against 2 of 150 transitions, $p = 0.012$; permutation test keeping each user's transitions together $p = 0.005$), which confirms that it is a property of the behavior rather than of Mapper. Prospectively, mixture uncertainty predicted neither shared endpoint (AUC 0.47 and 0.52), no better than Mapper confidence. The two methods therefore represent membership uncertainty differently: the mixture gives nearly hard probabilities, labels outliers confidently, and places its uncertainty between differently defined groups, whereas Mapper derives it from shared node memberships. Because there is no independent ground truth for which users truly lie on a boundary, these results show that the representations differ, not that one identifies boundaries better. Neither method's uncertainty predicts behavior change.

\subsection{Archetype trajectories (Section 4.3)}
The twelve quarters produced 2{,}057 quarterly profiles from 573 users. Between 245 and 282 users qualified in each quarter before the shutdown, between 39 and 48 in the second to fourth quarters of 2020, and between 84 and 142 in 2021. The archetype mix was steady before the shutdown, with long-dwell idlers the largest group in every quarter (Fig.~\ref{M-fig:trajectories}a).

Before the shutdown, 344 users contributed 1{,}038 quarter-to-quarter transitions. In 77.4\% of them the user stayed in the same archetype, against 25.5\% expected by chance, and in 84.5\% the user stayed in the same broad group (chance 34.2\%). Persistence differed by archetype (Fig.~\ref{M-fig:trajectories}b). Long-dwell idlers (86\%) and high-energy early commuters (84\%) were the most persistent. Mid-morning high-energy chargers (A2) were the least persistent (44\%), and when they moved, it was most often to A1 (24\% of their transitions). The most common move out of the short-stay group was from midday short stays (A4) to long-dwell idling (A5, 16\%), the same boundary identified by the shared node memberships in Section~\ref{M-sec:robust_results}. Afternoon top-up users (A3) never made this move (0 of 133 transitions from 65 users, against 34 of 214 transitions from 107 A4 users). The difference of 15.9 percentage points (user-level bootstrap 95\% interval 10.9 to 21.6) was significant both with Fisher's exact test ($p = 2.9 \times 10^{-8}$) and with a permutation test that keeps each user's transitions together ($p = 0.0002$). The move from midday short stays to long-dwell idling is therefore the most frequent observed transition pathway into long-dwell idling, a distinction that the three-group level, which merges A3 and A4, cannot show. It is a group-level pattern, not an individual forecast: 84\% of transitions from A4 did not lead to long-dwell idling. It is also an association, not a mechanism: the data do not show why these users begin to idle. The long-dwell group itself is almost the same at both levels (188 users at the three-group level, 184 of them in A5), so the five-archetype level adds information without changing the target of the idle-limit analysis below.

Changes of behavior were local on the Mapper graph. Between consecutive quarters, a user's home node moved by 1.1 edges on average, compared with 4.2 edges when destinations were shuffled among users ($p = 0.001$). In 90.0\% of transitions the user stayed within two edges of the previous position, against 27.2\% under the null (Fig.~\ref{M-fig:trajectories}c). Even transitions that changed archetype covered only 2.5 edges on average. Users therefore drift gradually rather than jumping between distant behaviors. As shown in the prospective test below, however, this locality is a property of the behavior itself and is at least as strong in the descriptor space.

The full-period confidence score anticipated these movements. Users whose memberships spanned more than one archetype changed archetype in 38.1\% of their transitions, compared with 17.4\% for users with unanimous membership ($n = 72$ and 238; Mann--Whitney $p = 2.1 \times 10^{-5}$, rank-biserial $r = 0.29$). At the quarter level, profiles placed with confidence below 1.0 switched in the following quarter in 31.5\% of cases, against 6.5\% for profiles placed with full confidence.

Locality was not specific to the graph (Supplementary Table~\ref{S-tab:locality}). Ranked against all destinations of the same quarter pair, the true destination had a mean percentile of 0.12 on the Mapper graph, 0.05 in the nine-descriptor space, 0.07 in the PCA lens and 0.09 on a ten-nearest-neighbor graph, all far below the 0.5 expected for a random destination. Gradual change is therefore a property of the data, which the Mapper graph displays but does not reveal better than simpler geometries.

\textit{Prospective test and comparison with K-means.} The historical reference was built from 412 profiles (18{,}033 sessions before July 2019). Its Mapper graph had 77 nodes and 213 edges in two components and covered 79.6\% of these profiles, and its five archetypes agreed with the full-period archetypes of the same users with an ARI of 0.62. Placing the later quarters on this historical graph gave 419 quarter-to-quarter transitions from 255 users (Table~\ref{S-tab:prospective}). Users stayed in their archetype in 78.0\% of them. Placement confidence anticipated switching: profiles placed with confidence below 1.0 switched in the next quarter in 32.1\% of cases, against 4.0\% for profiles placed with full confidence (AUC 0.79, 95\% interval 0.74--0.84). The users' confidence in the historical period alone, before any test quarter, was a weaker but still informative predictor (38.6\% versus 16.9\%; AUC 0.58, 0.52--0.65). Changes of position remained local on the historical graph (1.2 edges on average against 5.0 when shuffled, $p = 0.001$).

The feeder pattern, by contrast, replicated on the historical graph. Its archetypes included a midday short-stay group similar to A4 (median arrival 12:00, connection 4.1~h, idle 0.9~h) and an afternoon group similar to A3 (arrival 16:00, connection 1.7~h, no idle time). In the test quarters, 19 of 100 transitions from the midday group (73 users) moved to the historical long-dwell archetype, against 0 of 26 from the afternoon group (20 users; Fisher's exact $p = 0.012$, user-level permutation $p = 0.004$) and 1 of 76 from all other short-stay groups ($p = 0.00016$ and $0.0002$). The pathway therefore holds when the groups are defined before the transitions are observed, although the afternoon group was small and zero observed moves do not mean that such moves cannot occur.

\subsection{Idle-limit what-if (Section 4.4)}
The effect is concentrated in the afternoon (Fig.~\ref{M-fig:policy}b). At JPL, mean weekday occupancy before March 2020 stayed above 42 of 52 ports from 08:00 to 14:45. With the A5 limit, mean occupancy at 14:00 fell from 42.9 to 25.9 vehicles, close to the 20.2 under the universal limit, whereas the morning peak changed little (44.1 to 39.8 at 10:00) because idling begins only after charging ends. At Caltech, occupancy at 14:00 fell from 27.7 to 21.6. These occupancy profiles show where capacity would be released; whether it would be used depends on demand that the data do not record. The freed afternoon ports coincide with the arrival of short-stay users (A3 and A4), whose median connection time is 3.1~h. As a theoretical equivalent rather than a prediction, the 30{,}200 busy port-hours freed by the A5 limit correspond to about 9{,}600 such short-stay sessions over the study period, if every freed hour were used.

\textit{Out-of-sample targeting comparison.} The historical Mapper long-dwell archetype contained 138 users, which set the budget for every rule. In the evaluation period (July 2019 to February 2020), Caltech never reached the busy threshold, so all busy-time relief arose at JPL; a 1~h limit for all users would have freed 17{,}957 busy port-hours. The Mapper selection captured 61.7\% of this (Table~\ref{M-tab:targeting}). The simple rule that ranks users by historical idle port-hours captured 62.6\%, and ranking by median idle time 61.7\%; neither differed significantly from Mapper (differences $+0.9$ and 0.0 percentage points, with intervals including zero). A K-means idle-risk score, which weights each user's soft cluster membership by the clusters' historical idle time, captured 61.6\%, the same as Mapper ($-0.1$ points, $-0.6$ to $+0.5$). Rules that pick a single K-means cluster did worse: the cluster with the largest idle burden, filled to the budget, captured 58.8\% ($-2.8$ points, $-3.5$ to $-2.2$). Selecting the K-means cluster with the highest median idle time failed: it contained only 14 users, none of whom contributed busy-time relief. Random users captured 26.7\% (5th to 95th percentile 19\% to 35\%). Because Caltech had no busy intervals in this period, the out-of-sample comparison is evidence from one congested site, not an independent confirmation at two sites.

Targeting therefore matters, and the Mapper archetype selects the right users, but it does not select them better than a direct ranking by past idle time or a K-means score built for the same purpose. Mapper was better only than rules that take a single K-means cluster, which placed the heaviest idlers either in a small extreme cluster or in a broader cluster mixed with other behavior; this reflects how a hard partition is used rather than a limit of K-means as a selection tool.

\subsection{External replication (Section 4.5)}
Public charging in Palo Alto differs strongly from the ACN workplaces (Table~\ref{M-tab:palo_alto}). The window contained 99{,}078 sessions at 59 ports on nine sites, and 2{,}921 driver profiles had at least five sessions. The median profile stayed connected for 1.6~h rather than 6.0~h, and only 13.8\% of connected time was idle, against 44.8\% at ACN. With unchanged settings, the Mapper graph had 42 nodes in three components and covered 93.2\% of profiles.

The structure was weaker. Clustering the graph into three groups gave short top-ups (2{,}046 users, median connection 1.3~h), medium charges (555 users, 2.9~h) and a small long-dwell group (122 users). Every further split separated groups of at most eight users, so the data support three groups rather than five, and the five-group solution was less stable than at ACN (median ARI 0.46, interquartile range 0.32 to 0.71, against 0.63). Short stays were not split by time of day as at ACN, so the midday pathway into long-dwell idling could not be tested: the two main groups moved into the long-dwell group at the same low rate (2.7\% and 2.9\% of quarterly transitions).

Four findings replicated. First, idle time was again concentrated in a small long-dwell group, whose median session left the vehicle idle for 0.45~h, against less than 0.01~h for the other groups. In the five-group solution, it contained 4.4\% of users but 23.3\% of idle port-hours, and 25\% of its own connected time was idle. Second, targeting it mattered: a 1~h idle limit for this group alone freed 22.7\% of the port-hours that the same limit would free for all users, against 4.4\% for random sets of the same size (5th to 95th percentile 2.3\% to 7.1\%). Third, the contrast with the Gaussian mixture held: 29.5\% of Mapper users lay between archetypes, whereas the mixture gave a posterior below 0.9 to 7.4\% of users and labeled 95\% of the 198 users outside the graph with a posterior of at least 0.9. The two methods agreed little on the groups (ARI 0.05) and on which users were uncertain (247 shared among 803, chance 237). Fourth, the archetypes were persistent, with users keeping their archetype in 81.3\% of 2{,}268 quarterly transitions, and the early warning held: profiles with long-dwell votes in their placement moved into the long-dwell group in the next quarter in 44 of 410 transitions, against 16 of 1{,}700 without such votes (user-level $p < 10^{-16}$). As at ACN, a simpler signal did as well: the AUC of the vote share was 0.81 and that of the current median idle time 0.85. These transitions were placed on the full-period graph. In the prospective test, on a graph built from sessions before July 2019 (2{,}034 profiles; long-dwell group of 116 users), profiles with long-dwell votes moved into the long-dwell group in 9 of 83 transitions, against 5 of 432 without such votes (user-level $p < 0.001$). The vote share reached an AUC of 0.78 (0.63 to 0.92), the same as the neighbor label share without the graph (0.79) and the current median idle time (0.81), and below the distance to the long-dwell centroid (0.86); no paired difference from the vote share was significant. With only 14 moves, these estimates are imprecise. The early warning therefore replicated prospectively in a different population, and again it was not specific to Mapper.

The ACN archetypes did not transfer as such. Placed on the fixed ACN graph, 94\% of Palo Alto profiles lay inside the ACN behavior space, but 99\% were labeled as ACN short stays (A3 or A4), and no profile was labeled as an ACN long-dwell idler. The Palo Alto long-dwell group mapped almost entirely to midday short stays (A4, 117 of 120 users), the ACN archetype that feeds long-dwell idling. The Palo Alto archetypes and the transferred ACN labels agreed poorly (ARI 0.03). Public drivers therefore occupy one corner of the workplace behavior space, and long-dwell idling there is a milder form of a behavior that at ACN is still a short stay. The archetypes are specific to the setting, whereas the concentration of idle time, the value of targeting, the uncertainty contrast with a Gaussian mixture and the early-warning signal carry over. Because the tested populations and the number of events differ, these are replications of selected findings, not a demonstration that the full model generalizes.

In South Korea, 956 user profiles (69{,}618 sessions) had at least five sessions. With seven descriptors and unchanged settings, the Mapper graph had 71 nodes in two components and covered 89.1\% of profiles. Five or six groups were supported; further splits separated groups of four users. The five groups were separated mainly by charger type and session length: fast-charger top-ups (197 users, median 0.7~h at 37~kW), slow short top-ups (294 users, 0.7~h), medium slow sessions (256 users, 2.3~h), long slow sessions (70 users, 4.1~h) and a small group of evening high-energy users (35 users, arrival around 19:00, 44~kWh). Five-group stability was moderate (median ARI 0.57, interquartile range 0.47 to 0.62). The contrast with the Gaussian mixture replicated a third time: 35.3\% of Mapper users lay between archetypes, the mixture gave a posterior below 0.9 to 20.1\% of users and labeled 89\% of the 104 users outside the graph with a posterior of at least 0.9, and the two methods agreed little on the groups (ARI 0.19) or on which users were uncertain (116 shared among 301, chance 106). Users kept their archetype in 73.9\% of 900 quarterly transitions, against 24.5\% expected by chance. Idle concentration, the idle limit, the early warning and the midday pathway could not be tested because idle time is not recorded.

\section{Additional analyses}
\label{S-supp:revision}
The analyses in this section were run with separate scripts (\texttt{review\_r1.py}, tables from \texttt{review\_r1\_tables.py}). They reuse the main pipeline unchanged, which reproduces the user labels of the main analysis exactly.

\subsection{Sessions analyzed and sessions left out}
\label{S-supp:selection}
User identifiers exist only for sessions started through the ACN application. Table~\ref{S-tab:selection} compares the sessions analyzed (identified users with at least five sessions) with identified users who had fewer sessions and with sessions that had no identifier. Sessions without an identifier were concentrated at the public Caltech garage (91\%). Only 49\% of Caltech sessions carried an identifier (16\% in 2018 and over 80\% from 2019, as use of the application grew), against 96\% at JPL. They were shorter, started later and delivered less energy than the sessions analyzed, so the archetypes describe identifiable, regular users. Idle time, however, took a similar share of connected time in every group, and the 44.8\% reported in the main text holds for all cleaned sessions as well as for the covered users.

\begin{table}[!htbp]
\centering
\small
\caption{Sessions analyzed and sessions left out (ACN, after cleaning). Values are session-level medians; the idle share is idle time as a percentage of connected time, summed over sessions. Sessions without a user identifier were not started through the ACN application.}
\vspace{12pt}
\label{S-tab:selection}
\begin{adjustbox}{max width=\textwidth}
\begin{tabular}{lrrrrrrrr}
\hline
Sessions & $n$ & JPL (\%) & Connection (h) & Charging (h) & Idle (h) & Arrival & Energy (kWh) & Idle share (\%) \\
\hline
Identifier, at least 5 sessions (analyzed) & 44,081 & 68 & 7.09 & 3.01 & 2.15 & 08:41 & 10.3 & 45.1 \\
Identifier, fewer than 5 sessions & 580 & 42 & 3.66 & 2.40 & 0.02 & 12:00 & 9.6 & 33.0 \\
No user identifier & 16,304 & 9 & 4.23 & 2.13 & 0.64 & 10:49 & 5.6 & 43.9 \\
All cleaned sessions & 60,965 & 52 & 6.30 & 2.76 & 1.60 & 09:13 & 9.0 & 44.8 \\
\hline
\end{tabular}
\end{adjustbox}
\end{table}

\subsection{The A3--A4 split across Mapper settings and without clustering}
\label{S-supp:split_configs}
The split between afternoon top-ups (A3) and midday short stays (A4) was recovered in seven of the eleven Mapper settings next to the selected one (Table~\ref{S-tab:split_configs}); the label agreement with the selected solution had a median ARI of 0.59 (minimum 0.45). It was not recovered with 10 intervals at 50\% overlap (both radii), with 15 intervals at 50\% overlap and $\varepsilon = 1.1$, or with 20 intervals at 40\% overlap and $\varepsilon = 1.1$; three of these four graphs covered less than 80\% of profiles or broke into several components.

To test the midday contrast without any archetypes, pre-shutdown quarterly profiles with a median connection time below 6~h were split by median arrival time. Profiles arriving before 12:30 moved into A5 in the next quarter in 41 of 196 transitions (102 users), against 11 of 209 (104 users) for later arrivals (Fisher's exact $p = 2.3\times10^{-6}$; permutation of users' groups $p = 0.0002$). With a long-dwell outcome defined directly from the descriptors (next-quarter median connection at least 6~h and median idle time at least 3~h), the rates were 22 of 196 against 10 of 209 (user-level $p = 0.016$); 78\% of these outcomes were also placed in A5. The contrast held with cut-offs at 12:00 (21 of 168 against 11 of 237, $p = 0.007$) and 13:00 (24 of 220 against 8 of 185, $p = 0.013$).

At the three-group level, users stayed in the same broad group in 84.5\% of transitions, and 34 of 347 short-stay transitions (9.8\%) moved into the long-dwell group. All 34 came from A4, which only the five-group level shows. The 34 moves were made by 32 distinct users of the 107 who contributed transitions from A4 (65 users contributed the 133 transitions from A3); of the 20 movers observed in the following quarter, 15 remained in A5, 3 returned to A4 and 2 moved to A2.

\begin{table}[!htbp]
\centering
\small
\caption{The A3--A4 split across Mapper settings near the selected one (full data, five archetypes). ARI with the selected solution over users covered in both. The split counts as recovered when the full-data A3 and A4 users fall mainly in different groups, neither of which is the group holding most A5 users. A3 and A4 kept: share of each archetype's users in its majority group.}
\vspace{12pt}
\label{S-tab:split_configs}
\begin{adjustbox}{max width=\textwidth}
\begin{tabular}{lrrrrrlrr}
\hline
Intervals & Overlap & $\varepsilon$ & Coverage (\%) & Components & ARI & Split recovered & A3 kept (\%) & A4 kept (\%) \\
\hline
10 & 40\% & 1.1 & 77.0 & 4 & 0.64 & Yes & 97 & 73 \\
10 & 40\% & 1.3 & 88.9 & 1 & 0.59 & Yes & 57 & 75 \\
10 & 50\% & 1.1 & 79.3 & 3 & 0.59 & No & 59 & 67 \\
10 & 50\% & 1.3 & 89.5 & 1 & 0.54 & No & 58 & 57 \\
15 & 40\% & 1.1 & 69.1 & 3 & 0.64 & Yes & 90 & 47 \\
15 & 40\% & 1.3 & 83.5 & 1 & 0.51 & Yes & 51 & 79 \\
15 & 50\% & 1.1 & 74.7 & 4 & 0.45 & No & 71 & 72 \\
15 (selected) & 50\% & 1.3 & 88.3 & 1 & 1.00 & Yes & 100 & 100 \\
20 & 40\% & 1.1 & 61.3 & 3 & 0.57 & No & 64 & 74 \\
20 & 40\% & 1.3 & 74.2 & 3 & 0.59 & Yes & 97 & 57 \\
20 & 50\% & 1.1 & 69.8 & 4 & 0.64 & Yes & 51 & 77 \\
20 & 50\% & 1.3 & 82.3 & 1 & 0.55 & Yes & 52 & 65 \\
\hline
\end{tabular}
\end{adjustbox}
\end{table}

\subsection{What the uncertainty scores track}
\label{S-supp:boundary_check}
Without ground truth on boundary membership, Mapper and mixture uncertainty were compared with four independent evaluation measures related to ambiguity that neither method used (Table~\ref{S-tab:boundary_check}). These measures show what each score reflects; none of them defines a true behavioral boundary, so they do not validate boundary membership. Mapper uncertainty was more closely related to the imprecision of a user's profile, measured by resampling the user's sessions; mixture uncertainty was more closely related to session-to-session variability in idle and connection time; and the two did not differ for quarter-to-quarter change. All correlations were below 0.3. Each score also anticipated the instability of its own label under session resampling to a similar degree (Spearman 0.43 for Mapper and 0.45 for the mixture): Mapper labels changed in 25\% of resamples for boundary users and 6\% for unanimous users, and mixture labels in 37\% for users with a largest posterior below 0.9 and 13\% for the others. Mapper uncertainty was more closely related to the instability of mixture labels (0.20) than mixture uncertainty was to the instability of Mapper labels (0.09). The two scores therefore capture different aspects of ambiguity, and neither dominates.

\begin{table}[!htbp]
\centering
\small
\caption{What each uncertainty score tracks: Mapper uncertainty (1 $-$ confidence) and Gaussian-mixture uncertainty (1 $-$ largest posterior) against measures of ambiguity that neither method used, for covered users. Profile imprecision is the mean distance, in the standardized descriptor space, of 100 bootstrap profiles (sessions resampled with replacement) from the user's profile. Quarter-to-quarter change is the mean distance between consecutive pre-shutdown quarterly profiles (users with at least one transition). AUC: identifying the top quarter of users on each measure; interval: paired user-level bootstrap, 2,000 resamples. \rev{kNN entropy: entropy of the archetype labels among a user's ten nearest covered neighbors, without the graph. Random: 2.5th to 97.5th percentile of the AUC of 2,000 random scores.}}
\vspace{12pt}
\label{S-tab:boundary_check}
\begin{adjustbox}{max width=\textwidth}
\begin{tabular}{lrrrrrrrll}
\hline
Measure & Users & \multicolumn{2}{c}{Spearman} & \multicolumn{4}{c}{AUC, top quarter} & Mapper $-$ mixture AUC & \rev{Mapper $-$ kNN AUC} \\
 & & Mapper & Mixture & Mapper & Mixture & \rev{kNN entropy} & \rev{Random} & (95\% interval) & \rev{(95\% interval)} \\
\hline
Profile imprecision (bootstrap spread) & 579 & $0.12$ & $0.04$ & 0.55 & 0.49 & \rev{0.56} & \rev{0.45--0.56} & $+0.065$ ($+0.003$ to $+0.129$) & \rev{$-0.004$ ($-0.055$ to $+0.048$)} \\
Within-user SD of idle time & 579 & $-0.07$ & $0.28$ & 0.48 & 0.56 & \rev{0.48} & \rev{0.45--0.55} & $-0.081$ ($-0.141$ to $-0.017$) & \rev{$+0.001$ ($-0.051$ to $+0.050$)} \\
Within-user SD of connection time & 579 & $0.08$ & $0.24$ & 0.53 & 0.59 & \rev{0.57} & \rev{0.45--0.55} & $-0.063$ ($-0.125$ to $-0.001$) & \rev{$-0.036$ ($-0.086$ to $+0.016$)} \\
Quarter-to-quarter descriptor change & 310 & $0.08$ & $0.13$ & 0.57 & 0.57 & \rev{0.58} & \rev{0.43--0.57} & $+0.002$ ($-0.089$ to $+0.095$) & \rev{$-0.009$ ($-0.079$ to $+0.063$)} \\
\hline
\end{tabular}
\end{adjustbox}
\end{table}

\subsection{Idle limit with compliance that falls with idle time}
\label{S-supp:compliance}
In the main analysis, compliance is complete, and uniform partial compliance scales every policy by the same factor. Table~\ref{S-tab:compliance} lets compliance fall with a user's median idle time instead, so that the heaviest idlers comply least. The universal limit then loses relief as well, and the share recovered by the long-dwell limit falls only from 77\% to 65\% under the steepest gradient.

\begin{table}[!htbp]
\centering
\small
\caption{Idle-limit what-if (1~h grace, busy intervals, 2018--2021) when compliance falls linearly with a user's rank on median idle time, from 100\% for the least idle user to the value shown for the most idle. Uniform partial compliance scales both policies equally and leaves the targeted share unchanged. Random sets of 185 users recovered 31\% of the universal relief under the 100\% to 50\% gradient.}
\vspace{12pt}
\label{S-tab:compliance}
\begin{adjustbox}{max width=\textwidth}
\begin{tabular}{lrrrr}
\hline
Compliance & Universal limit (thousand busy port-h) & Universal, \% of full compliance & A5 limit (thousand busy port-h) & A5 share of universal (\%) \\
\hline
100\% for all (main analysis) & 39.3 & 100 & 30.2 & 77 \\
100\% to 75\% & 31.5 & 80 & 23.6 & 75 \\
100\% to 50\% & 23.7 & 60 & 17.0 & 72 \\
100\% to 25\% & 15.9 & 41 & 10.4 & 65 \\
\hline
\end{tabular}
\end{adjustbox}
\end{table}

 \section{Further robustness analyses}
\label{S-supp:revision2}
The analyses in this section were run with further separate scripts (\texttt{review\_\allowbreak r2.py}, tables from \texttt{review\_\allowbreak r2\_\allowbreak tables.py}, figure from \texttt{review\_\allowbreak r2\_\allowbreak figure.py}). Like those in Section~\ref{S-supp:revision}, they reuse the main pipeline unchanged, which reproduces the user labels of the main analysis exactly.

\subsection{Driver inputs, scheduling and vehicles}
\label{S-supp:driver_inputs}
The ACN network schedules charging adaptively, so the charging-completion time marks when a vehicle stopped drawing current, which can follow a full battery, a met energy request or a vehicle's own limit. Drivers enter a requested energy and a stated departure in the ACN application, and these inputs were available for 99.9\% of the 40{,}134 sessions of covered users (Table~\ref{S-tab:driver_inputs}); when a driver changed the input during a session, the most recent one was used.

Three results separate behavior from scheduling. First, long-dwell idlers stayed longer than they said: their median stated stay was 6.3~h against an actual stay of 8.7~h, and 53\% of their sessions ended more than 1~h after the stated departure, against 15\% for afternoon top-ups and 33\% for midday short stays. Of A5's idle time, 57\% fell before the stated departure, within a stay the driver had planned, and 43\% after it; A5 held 69\% of all idle time before the stated departure and 70\% of all idle time after it, so the concentration does not depend on which part is counted. Second, charging rarely ended because the request had been met: at least 95\% of the requested energy was delivered in 8\% of A5 sessions and 11\% of all sessions. In most sessions the vehicle stopped drawing current before the request was met, typically because requests exceeded what the battery could accept; idle time was higher in these sessions (47.5\% of connected time) than in sessions whose request was met (26.4\%). Third, the scheduler lowers rates when vehicles compete for capacity, which lengthens charging and shortens idle time; scheduling therefore makes the measured idle time conservative rather than inflating it.

Vehicles matter as well. In 83\% of A5 sessions and 71\% of A4 sessions the average power was at most 3.6~kW, consistent with onboard chargers of about 3.3~kW, against 13\% for A3 and 22--24\% for the high-energy archetypes. The data do not record vehicle models, so the long-dwell group cannot be split by vehicle, but its idle time arises from long stays combined with modest charging needs and slow chargers, not from scheduling.

\begin{table}[!htbp]
\centering
\small
\caption{\rev{Driver inputs and charging power by archetype (sessions of covered users, 2018--2021). Inputs are the requested energy and stated departure entered in the ACN application; the most recent input of each session is used, and stated stays outside 0--24~h are excluded. Idle time before the stated departure is idle time that ends no later than the departure the driver announced.}}
\vspace{12pt}
\label{S-tab:driver_inputs}
\begin{adjustbox}{max width=\textwidth}
\begin{tabular}{lrrrrrr}
\hline
 & A1 & A2 & A3 & A4 & A5 & All \\
\hline
\rev{Sessions} & \rev{5{,}611} & \rev{4{,}271} & \rev{3{,}970} & \rev{8{,}691} & \rev{17{,}591} & \rev{40{,}134} \\
\rev{With a driver input (\%)} & \rev{99.8} & \rev{100.0} & \rev{99.2} & \rev{100.0} & \rev{100.0} & \rev{99.9} \\
\rev{Stated stay, median (h)} & \rev{8.8} & \rev{7.3} & \rev{3.5} & \rev{3.6} & \rev{6.3} & \rev{6.0} \\
\rev{Actual stay, median (h)} & \rev{9.0} & \rev{6.1} & \rev{2.7} & \rev{3.8} & \rev{8.7} & \rev{7.1} \\
\rev{Actual $-$ stated departure, median (h)} & \rev{+0.2} & \rev{-0.1} & \rev{-0.4} & \rev{+0.2} & \rev{+1.2} & \rev{+0.4} \\
\rev{Left within 1~h of stated departure (\%)} & \rev{44} & \rev{36} & \rev{50} & \rev{42} & \rev{34} & \rev{39} \\
\rev{Left more than 1~h after stated departure (\%)} & \rev{28} & \rev{27} & \rev{15} & \rev{33} & \rev{53} & \rev{39} \\
\rev{Idle time before stated departure (\% of idle)} & \rev{68} & \rev{68} & \rev{54} & \rev{47} & \rev{57} & \rev{57} \\
\rev{At least 95\% of requested energy delivered (\%)} & \rev{20} & \rev{17} & \rev{12} & \rev{8} & \rev{8} & \rev{11} \\
\rev{Idle share of connected time, request met (\%)} & \rev{15} & \rev{23} & \rev{22} & \rev{29} & \rev{37} & \rev{26} \\
\rev{Idle share of connected time, request not met (\%)} & \rev{23} & \rev{33} & \rev{26} & \rev{39} & \rev{61} & \rev{47} \\
\rev{Average power, median (kW)} & \rev{5.0} & \rev{5.6} & \rev{5.8} & \rev{3.1} & \rev{2.8} & \rev{3.2} \\
\rev{Average power at most 3.6~kW (\% of sessions)} & \rev{24} & \rev{22} & \rev{13} & \rev{71} & \rev{83} & \rev{59} \\
\hline
\end{tabular}
\end{adjustbox}
\end{table}

\subsection{Concentration of idle time without archetypes}
\label{S-supp:lorenz}
\begin{figure}[!htbp]
    \centering
    \includegraphics[width=0.6\textwidth]{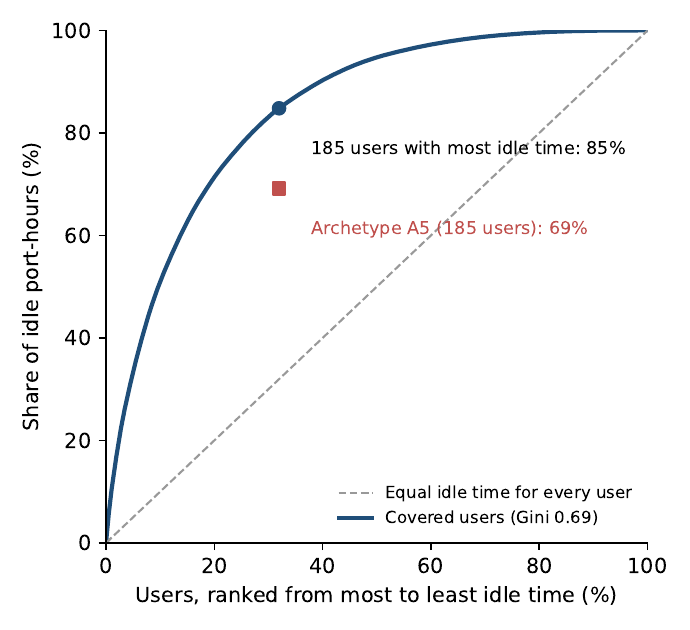}
    \caption{Lorenz curve of idle port-hours per covered user (all sessions, 2018--2021), with users ranked from most to least idle time. The circle marks the 185 users with the most idle time and the square the 185 users of the long-dwell archetype A5.}
    \label{S-fig:lorenz}
\end{figure}

Because median idle time is one of the nine descriptors, the share of idle time held by A5 is partly built into its definition. Figure~\ref{S-fig:lorenz} shows the concentration without archetypes. The Gini coefficient of idle port-hours per covered user was 0.69 (0.68 over all 656 profiled users); the 10\% of users with the most idle time held 51\% of it, and the 185 users with the most idle time held 85\%, against 69\% for the 185 users of A5. The two sets shared 112 users. In the idle-limit what-if, a ranking by idle port-hours therefore recovers more busy-time relief in sample (91\%) than the archetype (77\%), whereas a ranking by median idle time, the descriptor itself, recovers the same (76\%; main Table~\ref{M-tab:policy}). Ranked by idle port-hours, users are selected on the outcome; out of sample, where selection precedes evaluation, the archetype and the rankings performed alike (main Table~\ref{M-tab:targeting}).

\subsection{\revf{Residual-occupancy sensitivity scenario}}
\label{S-supp:lower_bound}
Busy intervals in the main analysis are defined from the observed occupancy, which includes the idle vehicles that the limit removes. \revf{To test how much of the relief falls in intervals that would remain busy,} occupancy was recomputed at one-minute resolution after the 1~h limit, the busy intervals were redefined from it with the same 80\% threshold, and freed time was counted only in intervals that remained busy. Busy time at JPL fell from 2{,}594~h to 973~h under the universal limit and to 1{,}038~h under the A5 limit, and at Caltech from 261~h to 173~h and 199~h. Freed busy port-hours fell from 39{,}300 to 2{,}865 for the universal limit and from 30{,}200 to 3{,}191 for the A5 limit; the A5 \revf{value} exceeds the universal one because the A5 limit leaves more intervals busy. Counted in the intervals that remain busy under the universal limit, the A5 limit freed 2{,}590 port-hours, 90\% of the universal \revf{value}. Most of the measured relief therefore consists of intervals that the limit itself would make non-busy: the limit relieves congestion directly, and the capacity freed in intervals that stay busy is small. \revf{This restriction is a sensitivity scenario, not a lower bound on additional charging demand served: the data do not record drivers who were waiting for a port.}

\subsection{Distance-matched comparison of the two short-stay archetypes}
\label{S-supp:matched}
For each pre-shutdown transition from A3 or A4, the distance of the quarterly profile from the A5 centroid was measured in the standardized nine-dimensional space. A3 transitions lay farther from A5 (median 4.6) than A4 transitions (3.3), and within A4 the move into A5 became rarer with distance (19 of 72, 8 of 71 and 7 of 71 transitions from the nearest to the farthest third; no A4 transition at least as far as the median A3 transition moved, 0 of 13). Each A3 transition was matched without replacement to the A4 transition with the closest distance, within a caliper of 0.25 standard deviations of the distance (0.25 units). Of the 133 A3 transitions, 65 found a match. In the matched sample, A4 transitions moved into A5 in 6 of 65 cases and A3 transitions in 0 of 65 (Fisher's exact $p = 0.028$; permutation of users' groups $p = 0.010$). Distance alone predicted the move with an AUC of 0.79 across both archetypes and 0.66 within A4.

\subsection{Like-for-like stability}
\label{S-supp:stability_r2}
In the stability analysis of the main text, Mapper agreement is computed on users covered in both runs, which leaves out about 16\% of the least regular users in each subsample, whereas K-means was scored on all users. Over the same 50 subsamples, the K-means agreement on the users covered in both Mapper runs was 0.59 (interquartile range 0.45--0.70), the same as on all users (0.59, 0.43--0.67), against 0.63 (0.56--0.68) for Mapper. Scored on all users, with users uncovered in either run assigned to that run's nearest archetype centroid, Mapper reached 0.60 (0.53--0.65). The two methods are therefore about equally stable whichever users are compared.

\subsection{Distinct values of the confidence score}
\label{S-supp:ties}
A user's confidence is the share of their node memberships that support the assigned archetype. Covered users belonged to a median of four nodes, and 29 belonged to a single node, so the score took only four values in the selected graph: 1 (415 users), 0.75 (81), 0.67 (16) and 0.5 (67). All AUCs in the paper count tied users as one half (the midrank convention), which equals the average AUC over random orderings of the ties. Ordering the ties at random changes individual AUCs considerably: for profile imprecision, 500 random orderings gave AUCs from 0.51 to 0.61 around the reported 0.55, and for quarter-to-quarter change from 0.49 to 0.64 around 0.57. The coarseness of the score is one reason its associations with the independent measures are weak and imprecise.

\subsection{Multiple testing}
\label{S-supp:holm}
Table~\ref{S-tab:holm} applies the Holm correction to the ten confirmatory tests of the behavioral findings. All ten remain significant at the 5\% level after correction (largest adjusted $p = 0.040$). The remaining tests in the paper, including the comparisons of AUCs between signals and the checks in the Supplementary Material, are exploratory.

\begin{table}[!htbp]
\centering
\small
\caption{Holm correction over the ten confirmatory tests of the behavioral findings. Unadjusted $p$-values as reported in the main text; permutation $p$-values are limited by the number of permutations.}
\vspace{12pt}
\label{S-tab:holm}
\begin{adjustbox}{max width=\textwidth}
\begin{tabular}{lrr}
\hline
\rev{Test} & \rev{$p$} & \rev{Holm-adjusted $p$} \\
\hline
\rev{Boundary users switch more often (Mann--Whitney)} & \rev{$2.1\times10^{-5}$} & \rev{$2.1\times10^{-4}$} \\
\rev{A4 vs. A3 into A5, user-level permutation} & \rev{$2.0\times10^{-4}$} & \rev{$0.0018$} \\
\rev{No clustering, earlier arrivals into A5 (user permutation)} & \rev{$2.0\times10^{-4}$} & \rev{$0.0018$} \\
\rev{Locality against shuffled destinations} & \rev{$0.001$} & \rev{$0.007$} \\
\rev{Archetype kept after the shutdown vs. baseline (Fisher)} & \rev{$0.005$} & \rev{$0.030$} \\
\rev{Early warning, any A5 vote, prospective (GEE)} & \rev{$0.006$} & \rev{$0.030$} \\
\rev{A4 vs. A3 into A5, matched on distance to A5 (user permutation)} & \rev{$0.010$} & \rev{$0.040$} \\
\rev{Prospective midday vs. afternoon (Fisher)} & \rev{$0.012$} & \rev{$0.040$} \\
\rev{No clustering, earlier arrivals into long dwell (user permutation)} & \rev{$0.016$} & \rev{$0.040$} \\
\rev{Early warning, any A5 vote, retrospective (GEE)} & \rev{$0.023$} & \rev{$0.040$} \\
\hline
\end{tabular}
\end{adjustbox}
\end{table}

\FloatBarrier
\clearpage
\bibliography{bibliography/references}

\end{document}